\documentclass[amssymb,amsmath,twocolumn,superscriptaddress,nofootinbib,floatfix]{revtex4-2}
\usepackage{graphicx}
\usepackage{bm}
\usepackage{amssymb,amsmath}
\usepackage{mathrsfs}
\usepackage{latexsym}
\usepackage{color}
\usepackage{dcolumn}
\usepackage[colorlinks=true,citecolor=blue,urlcolor=blue]{hyperref}
\usepackage{multirow}
\usepackage{soul}
\usepackage{xspace}
\usepackage{orcidlink}
\usepackage{tabularx}
\usepackage{array}
\usepackage{bold-extra}
\usepackage{ragged2e}

\newcommand\Tstrut{\rule{0pt}{2.6ex}}         
\newcommand\Bstrut{\rule[-0.9ex]{0pt}{0pt}}   

\newcommand{\chieff}{\chi_{\textrm{eff}}}

\newcommand{\maxL}{\mathrm{max.}\,\mathcal{L}}
\newcommand{\sigmameas}{\sigma_\mathrm{meas}}
\newcommand{\Nobs}{N_\mathrm{obs}}
\newcommand{\Nbins}{N_\mathrm{bins}}
\newcommand{\xmaxL}{x_i^{\mathrm{obs}}}
\newcommand{\erf}{\mathrm{erf}}
\newcommand{\Pdet}{P_\mathrm{det}}
\newcommand{\PixelPop}{{\scshape PixelPop}\xspace}

\graphicspath{{./}{figures/}}

\definecolor{smgreen}{rgb}{0.26, 0.625, 0.277}
\definecolor{jhred}{rgb}{0.7, 0.2, 0.2}
\definecolor{amfviolet}{RGB}{97,23,124}

\allowdisplaybreaks

\newcommand{\CCA}{\affiliation{Center for Computational Astrophysics, Flatiron Institute, New York, NY 10010, USA}}
\newcommand{\CUNY}{\affiliation{Graduate Center, City University of New York, 365 5th Avenue, New York, NY 10016, USA}}
\newcommand{\MITLab}{\affiliation{LIGO Laboratory, Massachusetts Institute of Technology, Cambridge, MA 02139, USA}}
\newcommand{\MITKavli}{\affiliation{Kavli Institute for Astrophysics and Space Research, Massachusetts Institute of Technology, Cambridge, MA 02139, USA}}
\newcommand{\MITPhys}{\affiliation{Department of Physics, Massachusetts Institute of Technology, Cambridge, MA 02139, USA\\}}
\newcommand{\CITA}{\affiliation{Canadian Institute for Theoretical Astrophysics, University of Toronto, 60 St George St, Toronto, ON M5S 3H8, Canada}}

\begin{document}

\title{Put priors on what you want to measure: strongly- versus weakly-parametrized models in gravitational-wave population analyses}

\author{\orcidlink{0000-0001-5670-7046}Simona J.~Miller}\email{simona.miller@ligo.org}\CUNY 
\author{\orcidlink{0000-0002-5794-821X}Jack Heinzel} \email{jack.heinzel@ligo.org}\CCA
\author{\orcidlink{0000-0002-6121-0285}Amanda M.~Farah}\CITA  
\author{\orcidlink{0009-0003-8040-4936}Sofía Álvarez-López}\MITLab\MITKavli\MITPhys

\date{\today}

\begin{abstract}

Robust interpretation of the observed gravitational-wave source population requires distinguishing between features driven by data and those driven by modeling choices.
However, trade-offs between flexibility, uncertainty, and interpretability complicate comparison between strongly-parametrized and weakly-parametrized models, particularly for poorly constrained binary parameters such as black hole spins.
Motivated by discrepancies between strongly- and weakly-parameterized models for the binary black hole effective spin distribution inferred with the Fifth Gravitational-wave Transient Catalog, we present demonstrative case studies wherein we use a simple strongly-parametrized model (Gaussian) and weakly-parametrized model (series of bins) to recover the mean and standard deviation of simulated toy populations.
We prove that a Gaussian population model will always correctly infer an underlying population's mean and standard deviation, in the limit of no selection effects and under the assumption of Gaussian single-event likelihoods with uncertainty uncorrelated with source parameters.
In contrast, due to induced priors, binned population models' moment recovery depends strongly on the choice of prior on bin heights.
We identify that a Gaussian random field prior with a Mat\'ern kernel enables correct moment inference and robustly captures behavior in the distribution tails in one dimension. 
In two dimensions, however, this same prior tends to over-estimate widths of population features when narrowing onsets rapidly.
We propose placing priors directly onto quantities of interest (here, moments), even when using weakly-parametrized models, and show that this increases the accuracy of moment inference in the cases we consider.

\end{abstract}

\maketitle

\section{Introduction}\label{sec:intro}

The relative merits of strongly- versus weakly-parameterized models are a longstanding point of discussion in gravitational-wave (GW) population analyses for merging compact objects~\cite{GWTC4_RP,GWTC5_RP}.
\textit{Strongly-parameterized models} follow a fixed functional form that is characterized by a finite number of interpretable parameters that are (often) linked to a specific, underlying astrophysical interpretation. 
Examples include power laws, Gaussian distributions, gamma distributions, notch filters, etc.~or some mixture between them~\cite[e.g.,][]{Fishbach:2017zga,Talbot:2017yur,Talbot:2018cva,Fishbach:2018edt,Miller:2020zox,Edelman:2021fik}.
In contrast, \textit{weakly-parametrized models} assume a more flexible functional form characterized by a large number of parameters that are not linked to a specific astrophysical interpretation, such as histograms, splines, Gaussian processes, autoregressive processes, piecewise powerlaws, etc.~\cite[e.g.,][]{DelPozzo:2018dpu,Rinaldi:2021bhm,Edelman:2022ydv,Golomb:2022bon,Callister:2023tgi,Toubiana:2023egi,Farah:2024xub,Ray:2024hos,Heinzel:2024jlc,Tenorio:2025nyt,Alvarez-Lopez:2025ltt}. 
The two approaches can also be combined, resulting in \textit{hybrid models}: for instance, using a weakly-parametrized function to capture deviations from a strongly-parametrized baseline~\cite[e.g.,][]{Edelman:2021zkw,Farah:2023vsc,Godfrey:2023oxb,Alvarez-Lopez:2026ymo}, or allowing the parameters of a strongly-parametrized model to vary according to a weakly-parametrized function
\cite{Heinzel:2023hlb,Antonini:2025ilj,Antonini:2025zzw,Tong:2025xir,Alvarez-Lopez:2026ymo,Flanagan:2026ayy,Flanagan:2026btu,Plunkett:2026pxt,Alvarez-Lopez:2026aiw,Callister:2026llp,Heinzel:2026bqm}.

Varied model flexibility, hyper-parameter uncertainty, and astrophysical interpretability can make comparative assessment of the strongly-parametrized and weakly-parameterized approaches difficult. 
The former readily allows targeted investigations into specific population features, and due to being characterized by relatively few parameters, typically yields precise constraints and computational efficiency when scaling to higher dimensions. 
On the other hand, weakly-parameterized models have the advantage of flexibility: they can identify novel features in the data whereas strongly-parameterized models are limited by functional form.
Consistent findings when analyzing the same population with \textit{both} model types can serve as a test of result robustness \cite[e.g.,][]{GWTC3_RP, GWTC4_RP,GWTC5_RP}.
However, in cases where the two approaches are discrepant, we are left with the question of which to trust more.
Bayes factors (ratios between the marginal likelihoods of two models) are canonically used for such model comparison, but only go so far: they are often highly prior dependent, do not provide insight into which aspects of the population a given model fails to capture~\cite{Isi:2022cii,Chatziioannou:2024hju}, and may be prohibitively expensive to calculate for a weakly-parametrized model.

The distribution of spins across the binary black hole (BBH) population has proven particularly sensitive to modeling choices~\cite[e.g.,][]{Galaudage:2021rkt,Callister:2022qwb,Tong:2022iws,Vitale:2022dpa,Golomb:2022bon,Hussain:2024qzl,Vitale:2025lms,GWTC4_RP,GWTC5_RP}. 
Of particular interest, the inferred width of the distribution of the effective inspiral spin, $\chieff$ (the leading-order spin contribution to the inspiral of GW signals from coalescing BBHs) \cite{Damour:2001tu,Racine:2008qv,Ajith:2009bn}, is discrepant between several strongly-parameterized and weakly-parameterized models in the LIGO-Virgo-KAGRA (LVK) \cite{LIGOScientific:2014pky, VIRGO:2014yos, KAGRA:2020tym} Fourth and Fifth Gravitational-wave Transient Catalogs (GWTC-4.0, GWTC-5.0), as seen in Fig.~21 of Ref.~\cite{GWTC4_RP} and Figs.~4, 20, \& 21 of Ref.~\cite{GWTC5_RP}.
Curiously, the discrepancy is most stark for binaries with equal masses, where we have the most observational data.
Because different BBH formation channels yield $\chieff$ distributions that differ in mean and width~\cite[e.g.,][]{Zevin:2020gbd,Cheng:2023ddt,Ray:2026uhm}, robust moment inference is crucial for astrophysical interpretation.
In particular, the fraction of BBHs with moderately to highly negative $\chieff$ can be used to place constraints on the number of systems that form via hierarchical mergers \cite{Baibhav:2020xdf,Fishbach:2022lzq}---a fraction that directly corresponds to the inferred population width under many modeling assumptions.
Generally, robust inference of the tails of distributions can be important for identifying population outliers \cite[e.g.,][]{Fishbach:2019ckx,Mould:2026nle}.

In the face of disagreement between population models, the weakly-parametrized approach is often presented as preferable due to its inherent flexibility.
However, deciding to use \textit{any} model is still a choice: weakly-parametrized models are not fully agnostic and often come with non-trivial priors on quantities of interest, as we show in this work.
Characterizing the impact of such modeling choices is crucial for the robustness of results and downstream astrophysical conclusions.
Understanding when results are model-driven versus data-driven is especially important when comparing data-poor regions of parameter space (such as distribution tails) where all models necessarily extrapolate; when looking at poorly constrained parameters like black hole spins~\cite[e.g.,][]{Miller:2024sui,Vitale:2025lms}; and/or when dealing with the impact of uncertainty from estimating the population likelihood with a Monte Carlo integral~\cite{Talbot:2023pex,Heinzel:2025ogf}.
There is no such thing as an uninformative prior for an entire model and across all parameters, and there is no one-size-fits-all approach to modeling the population of merging compact objects. 

In this work, we explore the strengths and limitations of both strongly-parameterized and weakly-parameterized approaches using demonstrative case studies with simple, predominantly analytic toy models. 
We primarily focus on the ability of different models to infer the mean and standard deviation (equivalently, first two moments) of an underlying distribution, as these are fundamental, leading-order quantities which are often relevant for astrophysical interpretation.
Inspired by $\chieff$ discrepancies at equal masses (mass ratio $q\sim 1$) in GWTC-5.0~\cite{GWTC5_RP}, we use a Gaussian distribution for our simple strongly-parameterized model and a binned model for our weakly-parameterized model. 
For the latter, we look into the impact of different priors on the bins' heights.
Our main conclusions are as follows:

\begin{enumerate}
    \item \textbf{A Gaussian population model will always recover the correct mean and standard deviation of the true underlying population}, absent selection effects and assuming that single-event likelihoods are Gaussian with measurement uncertainty that is not a function of source parameters.
    \item \textbf{The ability of a binned model to accurately estimate the moments of a distribution depends strongly on the choice of prior.} If we assume the heights of each bin are independent under a Dirichlet prior, the model always over-estimates the underlying distribution's width. When instead using a prior based on a Mat\'ern Gaussian process over continuous fields \cite{Heinzel:2026} (``Mat\'ern prior," for short), we robustly infer moments in one dimension. 
    In two dimensions, interactions between implicit priors can lead to inaccuracy: even the Mat\'ern prior tends to over-estimate the widths of population features when narrowing onsets rapidly.
    \item Considering the above, \textbf{we advocate for placing priors directly on the features one wants to measure}, even when using weakly-parametrized models. For instance, we show that a model consisting of a Gaussian marginal distribution in one dimension with mean and standard deviation described by a binned distribution with a Mat\'ern prior in another dimension yields robust moment inference across two dimensions.
\end{enumerate}

The remainder of this paper is organized as follows. 
Section~\ref{sec:notation} introduces our notation and models.
In Sec.~\ref{sec:toy_models_1D}, we present results from one-dimensional population inference, and extend to two dimensions in Sec.~\ref{sec:toy_models_2D}. 
Section \ref{sec:better_priors} describes two methods for placing priors directly on quantities of inference (here, moments) for improved inference accuracy.
Finally, we conclude and offer practical guidance for model usage in Sec.~\ref{sec:conclusions_and_caveats}.

\section{Notation and models}
\label{sec:notation}

\textbf{\textit{Hierarchical Bayesian Inference:}}
Using hierarchical Bayesian inference \cite{Mandel:2009pc,Thrane:2019}, we compare the behavior of simple strongly-parametrized and weakly-parametrized models on simulated toy populations.
We use $\theta$ to denote single-event parameters and $\Lambda$ to denote population-level parameters.
By Bayes' theorem, the posterior probability density for $\Lambda$ given a catalog of $\Nobs$ independent observed events with data $\vec d = \{d_i\}_{\Nobs}$ is
\begin{equation}
    p(\Lambda \mid \vec d) = \frac{\mathcal{L}(\vec d\mid\Lambda) ~ \pi(\Lambda)}{Z(\vec d)}
    \label{eqn:pop_posterior}
\end{equation}
where the evidence $Z(\vec d)$ ensures that the posterior is normalized, 
\begin{equation}
    Z(\vec d) = \int\mathcal{L}(\vec d\mid\Lambda) \,\pi(\Lambda) \,d\Lambda~.
\end{equation}
Assuming some prior $\pi(\Lambda)$, we are then concerned with estimating the hierarchical likelihood,
\begin{equation}
    \mathcal{L}(\vec d\mid\Lambda) \propto \prod_{i=1}^{\Nobs} \frac{\int \mathcal{L}(d_i\mid\theta) \,p(\theta \mid \Lambda) \, d\theta}{\xi(\Lambda)}~, 
    \label{eqn:pop_likelihood}
\end{equation}
where $\mathcal{L}(d_i\mid\theta)$ are single-event likelihoods and $p(\theta \mid \Lambda)$ is the population model, describing the underlying astrophysical distribution of $\theta$. 
Strongly-parametrized models and weakly-parametrized models are broad categories of the functional forms one could choose for $p(\theta \mid \Lambda)$.
The detection efficiency,
\begin{equation}
    \xi(\Lambda) = \int p(\theta\mid\Lambda) \, \Pdet (\theta) \, d\theta ~,
    \label{eqn:xi}
\end{equation}
is the expected detectable fraction of the population described by $\Lambda$, where $\Pdet(\theta)$ is the probability that an individual event with parameters $\theta$ is detected.

\textbf{\textit{Calculating Moments:}} In this work, we are concerned with estimating the moments of underlying population distributions. 
The $n^\mathrm{th}$ moment of some distribution $f(x)$ is defined as 
\begin{equation}
    \mu_n = \int x^n f(x) dx~,
\end{equation}
integrated over the domain of $x$.
As we are working with probability density functions (PDFs), $f(x)$ is always normalized over the domain of $x$, meaning that the zeroth moment is always $\mu_0=1$.
The first moment of a distribution is its mean, which we denote $\mathrm{mean}[x]\equiv\mu_1$:
\begin{equation}
    \mathrm{mean}[x] = \int x\,f(x) \,dx~.
    \label{eqn:mu_integral}
\end{equation}
The second moment is related to the mean and variance, such that the standard deviation (square root of the variance) is $\mathrm{std[x]} \equiv \sqrt{\mu_2 - \mu_1^2}$, or equivalently,
\begin{equation}
    \mathrm{std[x]}^2 = \int (x-\mathrm{mean}[x])^2 \, f(x) \,dx~.
    \label{eqn:sigma_integral}
\end{equation}
We opt to report population level constraints on the standard deviation rather than $\mu_2$, as the former is more directly physically interpretable as the population width.

\textbf{\textit{Population models:}} We investigate the ability of two representative models to recover the mean and standard deviation of an underlying population:
\begin{enumerate}
    \item \textbf{Gaussian population model}: A simple strongly-parametrized model, characterized solely by the location $\mu$ and width $\sigma$, such that the PDF is
    \begin{align}
        p(\theta \mid \mu, \sigma)  = \frac{1}{\sqrt{2\pi} \sigma} ~\mathrm{exp}\left[{-\frac{1}{2} \left(\frac{\theta-\mu}{\sigma}\right)^2}\right]~,
         \label{eqn:gaussian_PDF}
    \end{align}
    which we also denote $\mathcal{N}(\theta \,|\, \mu, \sigma)$.
    The corresponding cumulative density function (CDF) for the Gaussian population model is 
    \begin{align}
        \Phi(\theta \mid \mu, \sigma) &  = \frac{1}{2}\left[ 1 + \erf\left( \frac{\theta-\mu}{\sqrt{2} \sigma}\right)\right]~.
    \label{eqn:gaussian_CDF}
    \end{align}
    When $x$ is unbounded, $\mu$ is exactly equal to the distribution's mean and $\sigma$ to its standard deviation.
    \item \textbf{Binned population model}: A simple weakly-parametrized model, consisting of $\Nbins$ bins with heights $\vec h$ and edges $\vec b$, such that the PDF is
    \begin{equation}
        p(\theta \mid \vec h, \vec b) = \sum_{k=1}^{\Nbins} h_k \, I_{[b_{k-1}, b_k)}(\theta)
        \label{eqn:binned_PDF}
    \end{equation}
    where $I_A[\theta]$ is the indicator function: $I_A[\theta]=1$ if $\theta\in A$ and $I_A[\theta]=0$ if $\theta \notin A$. We enforce \textit{a priori} that $\sum_{k=1}^{\Nbins} (b_k - b_{k-1})h_k = 1$. 
    
    We consider two variations of the binned model, which differ only in their priors on $\vec h$: the \textbf{Dirichlet-Binned} model, which uses a Dirichlet prior, and the \textbf{\PixelPop-Binned} model, which uses a Mat\'ern Gaussian process over continuous fields (``Mat\'ern prior") \cite{Heinzel:2024jlc,Alvarez-Lopez:2025ltt,Heinzel:2026}.
\end{enumerate}
For the Gaussian model, we calculate the mean and standard deviation posteriors analytically, as described in App.~\ref{app:analytic_L_derivations}, while for the binned models, we apply Eq.\eqref{eqn:mu_integral} and Eq.~\eqref{eqn:sigma_integral} to the inferred $p(\theta\,|\,\vec h, \vec b)$ over the posterior $p(\vec h, \vec b \,|\, \vec d)$. 
In Sec.~\ref{sec:toy_models_1D} we use these models directly in one dimension, and in Sec.~\ref{sec:toy_models_2D} we use them as building blocks for two-dimensional models.

\section{One dimensional inference}
\label{sec:toy_models_1D}

We first consider demonstrative examples in one dimension, looking at an event level parameter $\theta=x$ which, like $\chieff$, can take on any real value between $-1$ and $1$.
We simulate catalogs of events with values of $x$ drawn from a Skewnormal distribution, inspired by the marginal $\chieff$ distribution of BBHs~\cite{Banagiri:2025dxo,GWTC4_RP,GWTC5_RP}.
For a location $\chi$, scale $\varsigma > 0$, and shape $\varepsilon$, the PDF for a Skewnormal distribution is 
\begin{equation}
    p(x \mid \chi, \varsigma, \varepsilon) 
    = 2 \,\mathcal{N}\left(x \mid \chi, \varsigma\right) \Phi\left(x \mid \chi, \frac{\varsigma}{\varepsilon} \right).
    \label{eqn:skewnorm}
\end{equation}
where $\mathcal{N}$ and $\Phi$ are defined in Eq.~\eqref{eqn:gaussian_PDF} and Eq.~\eqref{eqn:gaussian_CDF}, respectively.
Consistent with the marginal $\chieff$ distribution inferred in GWTC-5.0~\cite{GWTC5_RP}, we choose a true underlying population with $\chi=-0.1$, $\varsigma=0.2$, and $\varepsilon=5$, the PDF of which is shown in the top left panel of Fig.~\ref{fig:box_and_whisker}.
The true mean and standard deviation of our simulated population are $\mathrm{mean}[x]=0.06$ and $\mathrm{std}[x]=0.12$.

We consider two limiting cases where the hierarchical likelihood (Eq.~\ref{eqn:pop_likelihood}) can be computed analytically for both the Gaussian and binned population models: first, a universe without measurement uncertainty on $x$ (Sec.\,\ref{subsec:motivating_example_delta_likelihoods}); second, one in which single-event likelihoods are Gaussian-distributed, but no selection effects act on $x$ (Sec.\,\ref{subsec:motivating_example_gaussian_likelihoods}).

\subsection{No single-event measurement uncertainty}
\label{subsec:motivating_example_delta_likelihoods}

\begin{figure*}
    \centering
    \includegraphics[width=0.95\textwidth]{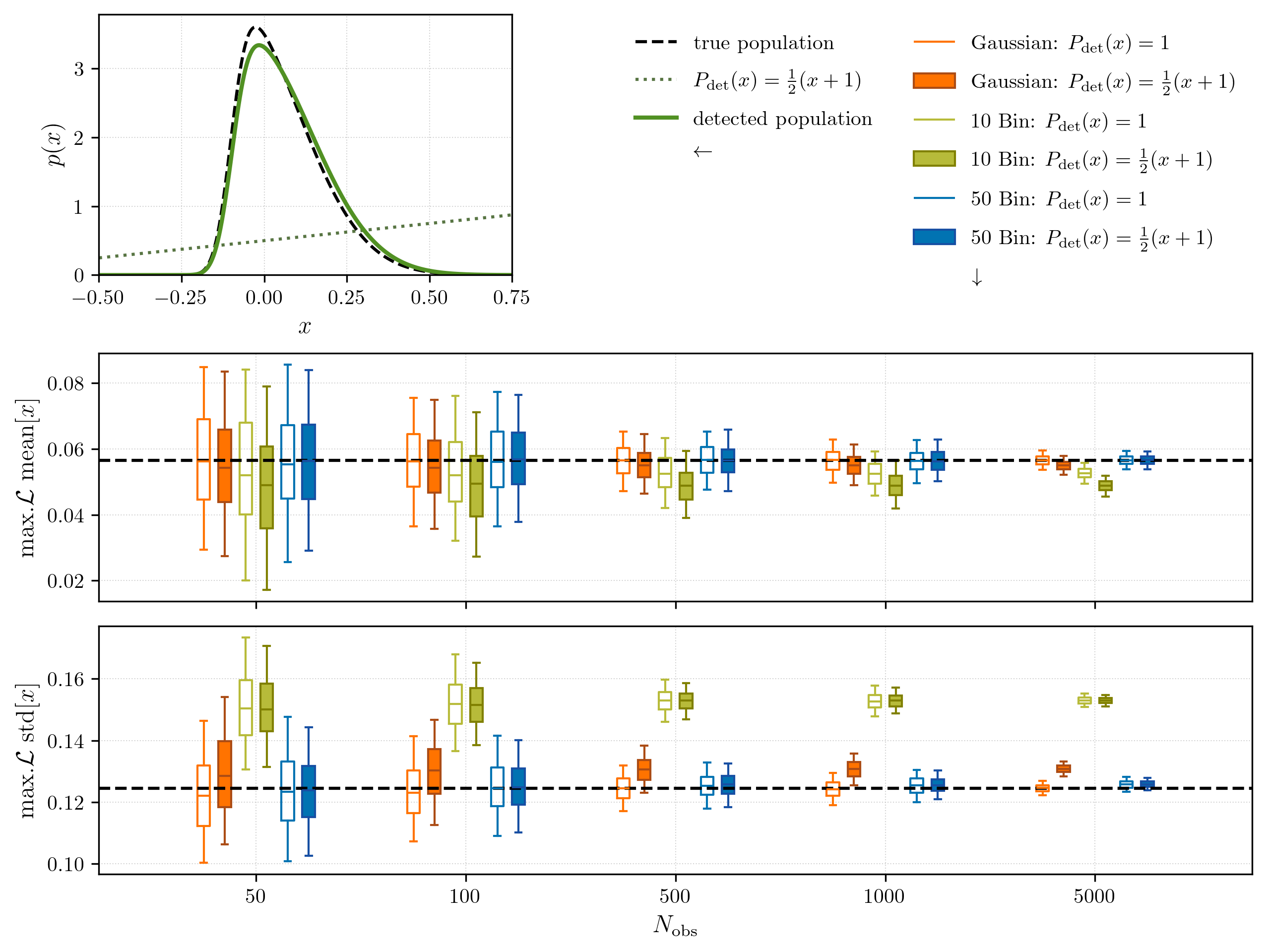}
    \caption{
    Demonstration of the impact of selection effects and larger catalog sizes on moment inference.
    \textit{Top:} True underlying Skewnormal population (black dashed), a linear detection probability $\Pdet(x)=\frac{1}{2}(x+1)$ (dotted), and the corresponding detected population (dark green solid).
    \textit{Middle, bottom:}
    Maximum likelihood population mean and standard deviation with the Gaussian (orange) model, binned model with 10 bins (light green), and binned model with 50 bins (blue) for catalogs with increasing numbers of events ($\Nobs$) and zero measurement uncertainty. 
    Each box and whisker plot summarizes data from 1,000 trials at that $\Nobs$.
    The boxes and whiskers enclose 50\% and 90\% of the data, respectively.
    Empty boxes have no selection effects while filled boxes have selection effects according to the detection probability shown in the top panel.  
   }
    \label{fig:box_and_whisker}
\end{figure*}

In the observational limit where $x$ has no measurement uncertainty, each single-event posterior is a delta function at the true value of $x$. 
The hierarchical likelihood in Eq.~\eqref{eqn:pop_likelihood} then becomes 
\begin{equation}
    \mathcal{L}(\vec d\mid\Lambda) \propto {\xi(\Lambda)}^{-\Nobs} \times \prod_{i=1}^{\Nobs} {p(x_i\mid \Lambda) }~.
\label{eqn:hL_general_no_sig_meas}
\end{equation}
We simulate catalogs with varying numbers of events with underlying values of $x$ drawn from the Skewnormal population defined above, subject to selection effects described by a linear detection probability, 
\begin{equation}
    \Pdet(x) = m(x-a)~,
    \label{eqn:pdet_toy_model}
\end{equation}
where $m$ and $a$ are, respectively, the slope and zero-crossing of $\Pdet$, which we condition to ensure that $0 \leq \Pdet \leq 1$ over the domain of $x$.
The corresponding detection fraction is
\begin{equation}
    \xi(\Lambda) =  m \int (x-a)\,p(x\mid \Lambda)\,dx ~.
\label{eqn:xi_when_Pdet_linear}
\end{equation} 
The \textit{detected} population corresponding to the underlying Skewnormal population with linear selection effects is
\begin{multline}
    p(x \mid \chi, \varsigma, \varepsilon, \mathrm{det})  
    \propto \\2 \,m(x-a)\,\mathcal{N}\left(x \mid \chi, \varsigma\right) \Phi\left(x \mid \chi, \frac{\varsigma}{\varepsilon} \right)~.
\end{multline}
We choose $m=1/2$, $a=-1$, which is a qualitatively similar but more extreme version of the selection function for $\chieff$ \cite{Miller:2020zox}, the impact of which is visualized in the top left panel of Fig.~\ref{fig:box_and_whisker}.
The hierarchical likelihoods for the Gaussian and binned models under the above assumptions are derived in App.~\ref{subapp:analytic_L_derivations_delta_likelihoods}.

To compare the two population models' respective abilities to estimate moments, we look at the mean and standard deviation corresponding to the maximum likelihood ($\maxL$) parameters as the catalog size ($\Nobs$) increases, with results presented in Fig.~\ref{fig:box_and_whisker}.
Using $\maxL$ values negates any potential bias from prior choices, which we explore in Sec.~\ref{subsec:motivating_example_gaussian_likelihoods} and onward.
For each value of $\Nobs$, we simulated 1,000 independent catalog instantiations, and contrast results with and without selection effects.

\textbf{Without selection effects, the Gaussian model accurately infers the mean and standard deviation.} 
This finding is not coincidental: Gaussian distributions are maximum entropy distributions for the first two moments~\cite{Jaynes:1957}, meaning they will \textit{always} correctly measure the mean and standard deviation of the true population (absent selection effects) even when the true population is non-Gaussian~(App.~\ref{subapp:analytic_L_optimization gaussian}).
In this case, the $\maxL$ values of the Gaussian population model's parameters $\mu$ and $\sigma$ are simply the mean and standard deviation of $\{x_i\}$ for the analyzed catalog,\footnote{
    Although $x$ is here defined on $[-1,1]$ rather than $(-\infty, \infty)$, the bulk of the PDF is sufficiently far from the domain edges that truncation negligibly impacts the moments inferred by the Gaussian population model.
}
as also observed by \citet{Isi:2022cii} in the context of hierarchical tests of general relativity. 
As $\Nobs$ increases, a random catalog instantiation becomes increasingly representative of the underlying population, and so there is less spread in the $\maxL$ moment recovery across catalog instantiations.

\textbf{Selection effects lead to biased estimates of the mean and standard deviation under the Gaussian population model.}
A selection function shifts the mean and standard deviation of the observed population from its true underlying values. 
While we self-consistently account for selection effects in our hierarchical inference framework, the impact of the selection function on the Gaussian population model is generically not the same as on an arbitrary underlying population, leading to biased moment inference (App.~\ref{subapp:analytic_L_optimization gaussian}, specifically Eq.~\ref{eqn:bias_in_gaussian_due_to_linear_selection} and Fig.~\ref{fig:selection_bias}). 

For the binned model, we present results with $\Nbins=10$ and $\Nbins=50$. 
\textbf{The 10-bin model consistently under-estimates the mean and over-estimates the standard deviation}, regardless of selection effects.
However \textbf{with 50 bins, the inferred moments converge to the truth, even in the presence of selection effects.}
As we explain in App.~\ref{app:analytic_L_optimization}, the $\maxL$ binned parameters are not strongly impacted by selection effects because, unlike the Gaussian model, the binned model directly parametrizes the probability in each bin.
For a given catalog, the $\maxL$ binned distribution is simply a histogram of $\{x_i\}$, with bin heights weighted by the average $P_{\rm det}$ over each bin (App.~\ref{subapp:analytic_L_optimization binned}).
The bin number itself is a prior choice: more bins render the model more flexible, meaning it can converge closer to the truth.

\subsection{Gaussian single-event likelihoods, no selection effects}
\label{subsec:motivating_example_gaussian_likelihoods}

\begin{figure*}
    \centering
    \includegraphics[width=\textwidth]{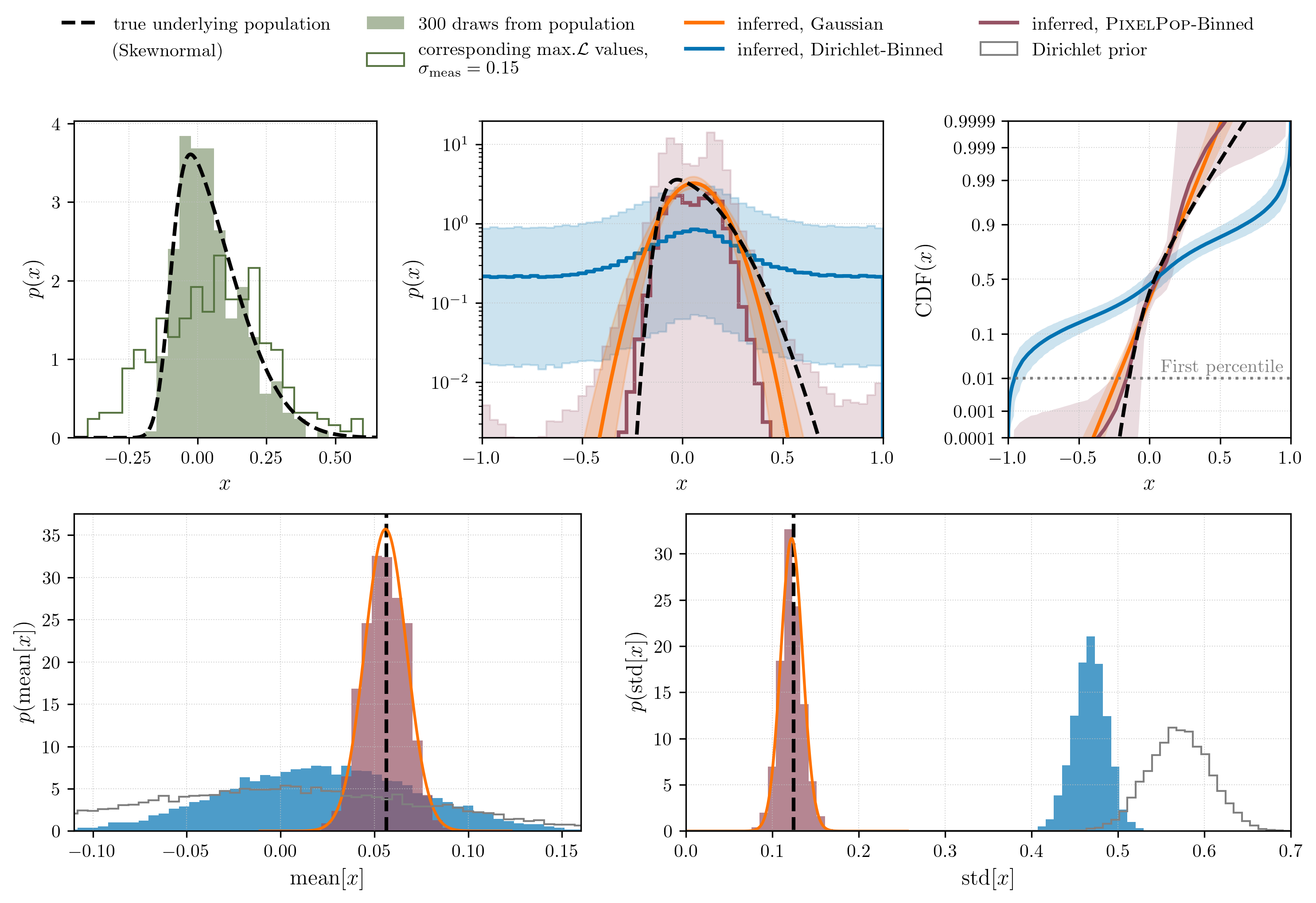}
    \caption{Demonstrative comparison of population distributions inferred with strongly-parametrized and weakly-parametrized models, assuming no selection effects.
    \textit{Top left}: The true underlying population is distributed as a Skewnormal in the fiducial parameter $x$ (black dashed). We draw 300 values of $x$ (solid green) and compute their corresponding $\maxL$ points, assuming that each single-event likelihood is Gaussian with $\sigmameas=0.15$ (empty green). 
    \textit{Top middle, right:} Median (solid) and 90\% CIs (shaded) for the reconstructed PDFs and CDFs under the Gaussian (orange), Dirichlet-Binned (blue), and \PixelPop-Binned (purple) population models.
    \textit{Bottom row:} Posterior distributions on the population mean and standard deviation as inferred by the three models. 
    Draws from the induced priors under the Dirichlet bin-height priors are shown in gray.}
    \label{fig:skewnorm_demo}
\end{figure*}

Moving towards realism, we must contend with noisy data.
To isolate the effects of measurement uncertainty from those of selection effects, we now explore a simulated catalog with a size and measurement uncertainty inspired by the observed $\chieff$ distribution in GWTC-5.0~\cite{GWTC5_cat,GWTC5_RP}, but assume all values of $x$ are equally detectable ($\Pdet(x)=1$). 
Gaussian single-event likelihoods are fully characterized by some measurement uncertainty, $\sigmameas$, such that
\begin{equation}
    \mathcal{L}(d_i \mid x) = \mathcal{N}(x \mid \xmaxL, \sigmameas),    
    \label{eqn:gaussian_event_likelihood_1D}
\end{equation}
where 
\begin{align}
     \xmaxL &\sim \mathcal{N}(x \mid x_i, \sigma_{\rm meas}), \quad 
     x_i \sim p(x\mid \Lambda_{\rm true})~.\nonumber 
\end{align}
Above, $x_i$ is the \textit{true} value of $x$ for the $i^{\rm th}$ event in the catalog, drawn from the underlying population distribution and $\xmaxL$ is the corresponding $\maxL$ value of $x$.
The hierarchical likelihood for the Gaussian and binned models under the above assumptions are derived in App.~\ref{subapp:analytic_L_derivations_gaussian_likelihoods}, both of which can be computed analytically given $\{\xmaxL\}$.

For the Gaussian population model, we assume uniform priors on $\mu$ and $\sigma$.
For the binned population model, we look at 50 equally spaced bins over the domain of $x$, which in Fig.~\ref{fig:box_and_whisker} was able to find the true $\maxL$ parameters.
We first use a Dirichlet prior on the bin heights, a simple choice under which each $h_k$ has the same marginal prior without imposing any coupling between neighboring bins or smoothness over the domain (Dirichlet-Binned model). 
Second, we use the \PixelPop-Binned model \cite{Heinzel:2024jlc}, which places a prior over the set of multi-dimensional continuous fields via a Mat\'ern Gaussian process using the stochastic partial differential equation approximation. 
Each dimension has a stationary length scale controlling the correlation length scale, and the field has a global smoothness and variance scale, as described in detail in Ref.~\cite{Heinzel:2026}.
For brevity, we will refer to these modeling decisions as the ``Mat\'ern prior."

We simulate a catalog of 300 events from the Skewnormal population with $\sigmameas = 0.15$ for all events, a representative measurement uncertainty for $\chieff$ across events in GWTC-5.0~\cite{GWTC5_cat}.
Figure~\ref{fig:skewnorm_demo} provides a summary of results. 
The top left panel shows values of $\{x_i\}$ (filled histogram) and $\{\xmaxL\}$ (empty histogram) for the analyzed catalog.
In the top central panel, we present the median and 90\% credible intervals (CIs) for the inferred PDFs under the Gaussian model (orange), Dirichlet-Binned model (blue), and \PixelPop-Binned model (purple).
Corresponding CDFs are shown in the top right panel, allowing us to better visualize behavior in the tails of the distribution.
The bottom row contains posterior probability distributions for the population mean and standard deviation.

As in  Sec.~\ref{subsec:motivating_example_delta_likelihoods}, \textbf{the Gaussian population model accurately infers the underlying population's mean and standard deviation}.
Gaussian single-event likelihoods where $\sigmameas$ is shared across all events in the catalog do not change the fact that, as a maximum entropy distribution, the Gaussian population model accurately infers moments
(App.~\ref{subapp:analytic_L_derivations_gaussian_likelihoods}).
The same is true when $\sigmameas$ is not shared across all events, but is independent of the source parameters (Fig.~\ref{fig:varying_sigma_meas}).

\textbf{The Dirichlet-Binned model correctly infers the population mean, but significantly over-estimates the standard deviation.}
This performance is prior-driven: the Dirichlet prior on bin heights induces non-uniform priors on mean and standard deviation which heavily disfavor narrow distributions, shown in gray in the bottom row of Fig.~\ref{fig:skewnorm_demo}.
Similar behavior was found in \citet{Essick:2022slj} in the context of using Dirichlet-type priors to constrain directional isotropy of GW sources, and was also identified for a previous version of the \PixelPop-Binned model used in GWTC-5.0~\cite{GWTC5_RP} when probing the $\chieff$-$q$ correlation~\cite[e.g.,][]{Callister:2021fpo,Heinzel:2023hlb}, under a different prior than we explore below.
These seemingly-standard modeling choices happen to imply problematic priors specifically on the population width.

The Gaussian and Dirichlet-Binned models' comparative abilities to infer moments persist regardless of the shape of the underlying population, number of bins, and single-event measurement uncertainty, as shown in App.~\ref{app:more_results_1D}.\footnote{
    One exception is that the Dirichlet-Binned model accurately estimates both moments in the case where the true underlying distribution has non-negligible support over the full domain of $x$, rather than being narrowly-distributed near the center of the domain like the $\chieff$-like Skewnormal population.
}
In fact, adding more bins to the Dirichlet model pushes the induced prior on the population standard deviation to even higher values (Fig.~\ref{fig:varying_sigma_meas}).
With an increased number of bins, the uncertainty on the recovered $p(x)$ itself increases: assuming no relationship between the heights of neighboring bins leads to an increased favoring of the prior as $\Nbins$ grows, since each individual bin contains progressively less information.
Consequently, including more bins pushes the \textit{bulk} of the posterior volume away from the $\maxL$ value of $\mathrm{std}[x]$, meaning that inference becomes more biased even as the $\maxL$ value converges to the truth (Fig.~\ref{fig:box_and_whisker}). 
The number of bins is itself a prior choice, analogous to a less or more flexible kernel in other weakly-parametrized models.

In contrast, \textbf{the \PixelPop-Binned model accurately infers the true mean and standard deviation of the underlying population}, matching the Gaussian posteriors nearly exactly.
Unlike with the Gaussian model, we measure large uncertainties in the \PixelPop-Binned PDF: below the scale of the single-event measurement uncertainty, the data cannot constrain whether or not there exist deep, narrow gaps in the distribution. 
However, these short range fluctuations hide the actual constraints, which are revealed by the inferred CDF (upper right panel of Fig.~\ref{fig:skewnorm_demo}). 
While the larger uncertainty in the population probability density indicates a broad uncertainty in the higher order moments, we deduce that the \PixelPop marginal posterior on the mean and standard deviation is essentially unchanged from the Gaussian model.
We compare Gaussian and \PixelPop-Binned results for a more information-rich catalog ($N_{{\rm obs}} = 1000$, $\sigma_{{\rm meas}} = 0.01$) in App.~\ref{app:more_results_1D}.

The inferred CDFs also illuminate each model's behavior in estimating the tails of the underlying distribution, where extrapolation is more likely to drive conclusions. 
Both the Dirichlet-Binned model and, to a lesser extent, the Gaussian model underestimate the first percentile of the true distribution (a proxy for the distribution minimum), indicated with the horizontal gray-dotted line in the top right panel of Fig.~\ref{fig:skewnorm_demo}.
Similar behavior is observed with the $\chieff$ distribution between strongly- and weakly-parameterized models in GWTC-4.0 \cite{GWTC4_RP}, with the former consistently inferring larger distribution minima than the latter.
On the other hand, \textbf{the \PixelPop-Binned model accurately recovers the first percentile}.
We find that estimates related to the distribution tails made by the Gaussian and Dirichlet-Binned models vary depending on the underlying population shape, and thus cannot be generalized from Fig.~\ref{fig:skewnorm_demo}, while the \PixelPop-Binned model always accurately recovers the tails in one dimension (Fig.~\ref{fig:demo_more_pops}).
We therefore caution that estimates of distribution tails using either Gaussian or binned models (under some priors) may be biased, regardless of the robustness of moment inference, with potential implications for tests of population outliers.

\section{Two dimensional inference}
\label{sec:toy_models_2D}

\begin{figure*}
    \centering
    \includegraphics[width=\linewidth]{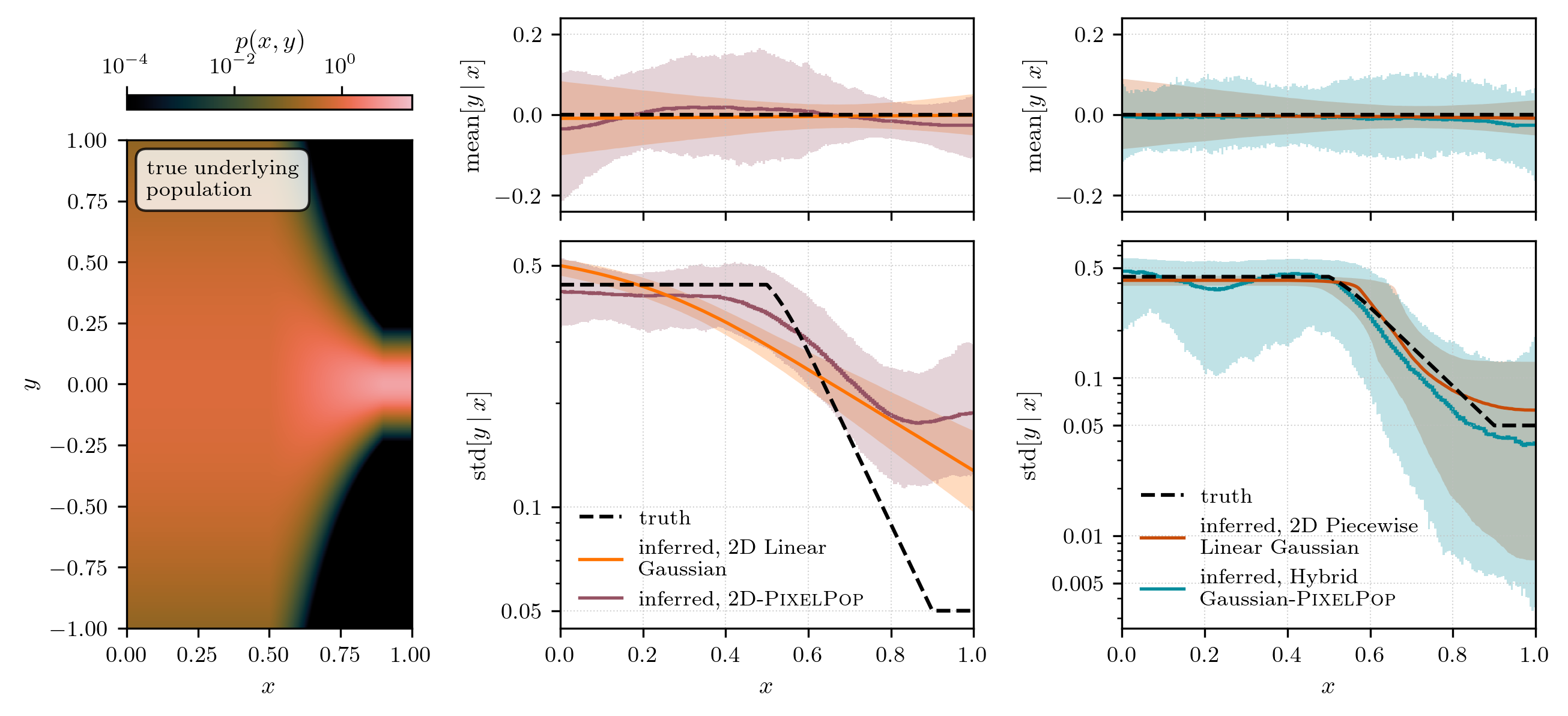}
    \caption{Two-dimensional inference on a population with a width that drops rapidly, using $\Nobs = 300$ observations with noise uncertainty $\sigmameas = 0.15$ along both the $x$- and $y$-axes.
    \textit{Left:} The probability density of the true underlying population.
    \textit{Middle, right:} The median (solid) and 90\% CIs (shaded) of the implied mean (top) and standard deviation (bottom) of the conditional $p(y \mid x)$, as a function of $x$, for four different population models (colors), as compared to the underlying truth (black-dashed).
    The central (right) column highlights a strongly parametrized model in orange (red) and a weakly parametrized model in purple (hybrid model in teal) which do not (do) accurately recover the underlying correlation between $x$ and the standard deviation of $y$.
    The corresponding inferred marginal and joint PDFs for $x$ and $y$ under each of the four models are shown in Fig.~\ref{fig:joint_and_marginal_2D}.}
    \label{fig:2D_mu_sigma_vs_x}
\end{figure*}

Having shown that the \PixelPop-Binned model correctly recovers the true moments of a one-dimensional distribution, we now investigate whether its accuracy generalizes to higher dimensions.
We consider a two-dimensional mock population with single-event parameters $\theta = \{x \in [0,1],y\in[-1,1]\}$ distributed following
\begin{align}
    &p(x) = U(0,1)~, \nonumber \\ 
    &p(y \mid x) = \mathcal{N}_{[-1,1]}(y \mid 0,\sigma_y(x)) ~, \label{eq: two d true population} \\
    & \sigma_y(x)  = 
    \begin{cases}
    0.5 & 0\le x < 0.5 \\
    0.5\cdot 10^{-2.5(x-0.5)} & 0.5\le x < 0.9
    \\
    0.05 & 0.9 \le x \le 1
    \end{cases} \nonumber
\end{align}
where $U$ denotes a uniform distribution and $\mathcal{N}_{[-1,1]}$ is a truncated Gaussian distribution on $[-1,1]$.

As visualized in the left-hand panel of Fig.~\ref{fig:2D_mu_sigma_vs_x}, the logarithm of the population width ($\log\sigma_y$) is piecewise linear: $\sigma_y = 0.5$ for $x < 0.5$, decreases exponentially from $\sigma_y=0.5$ to $0.05$ between $x\in [0.5,0.9)$, and then remains at $\sigma_y = 0.05$ for $x\ge 0.9$.
This population is loosely inspired by the distribution of $\chieff$ and $q$ in GWTC-5.0 (with $y$ analogous to $\chieff$ and $x$ analogous to $q$): $y$ is narrower at large $x$ and broader at small $x$~\cite{GWTC5_RP}.
We again simulate a GWTC-5.0-like catalog with $\Nobs = 300$ events and $\sigmameas = 0.15$ in both the $x$ and $y$ directions, and assume no selection effects act on $x$ or $y$.
A second catalog with higher information content is explored in App.~\ref{app:more_results_2D}. 

To recover the underlying population, we again use a strongly-parametrized model and a weakly parameterized model.
For the strongly-parametrized model, we follow \citet{Callister:2021fpo} and use a Gaussian distribution for $p(y)$ whose mean and log standard deviation evolve linearly with $x$: 
\begin{align}
    & p(y \mid \mu_0, \mu_1, \log\sigma_0, \log\sigma_1) = \mathcal{N}(y \mid \mu_y(x), \sigma_y(x)) \nonumber\\
    & \mu_y(x) = \mu_0 + (\mu_1 - \mu_0)\cdot x \label{eqn:2D_Linear_Gaussian_model}\\
    & \sigma_y(x) = 10^{\log\sigma_0 + (\log\sigma_1 - \log\sigma_0)\cdot x} \nonumber~.
\end{align}
For brevity, we call the above the ``2D Linear Gaussian" model.
For the weakly-parametrized approach, we use \PixelPop-Binned in two dimensions (for brevity, ``2D-\textsc{PixelPop}"), with 200 bins along each axis, or $40,000$ total. 
Even at its narrowest point, the standard deviation of the underlying distribution is never below the width of a single 2D-\PixelPop $y$-bin ($\Delta y = 0.01$), and so we expect the model to be able to properly resolve the true population. 
Unlike in Sec.~\ref{sec:toy_models_1D}, inference with the above two-dimensional models is no longer analytically tractable; we therefore use Monte Carlo sampling to estimate the hierarchical likelihood.

\begin{figure*}
    \centering
    \includegraphics[width=0.48\linewidth]{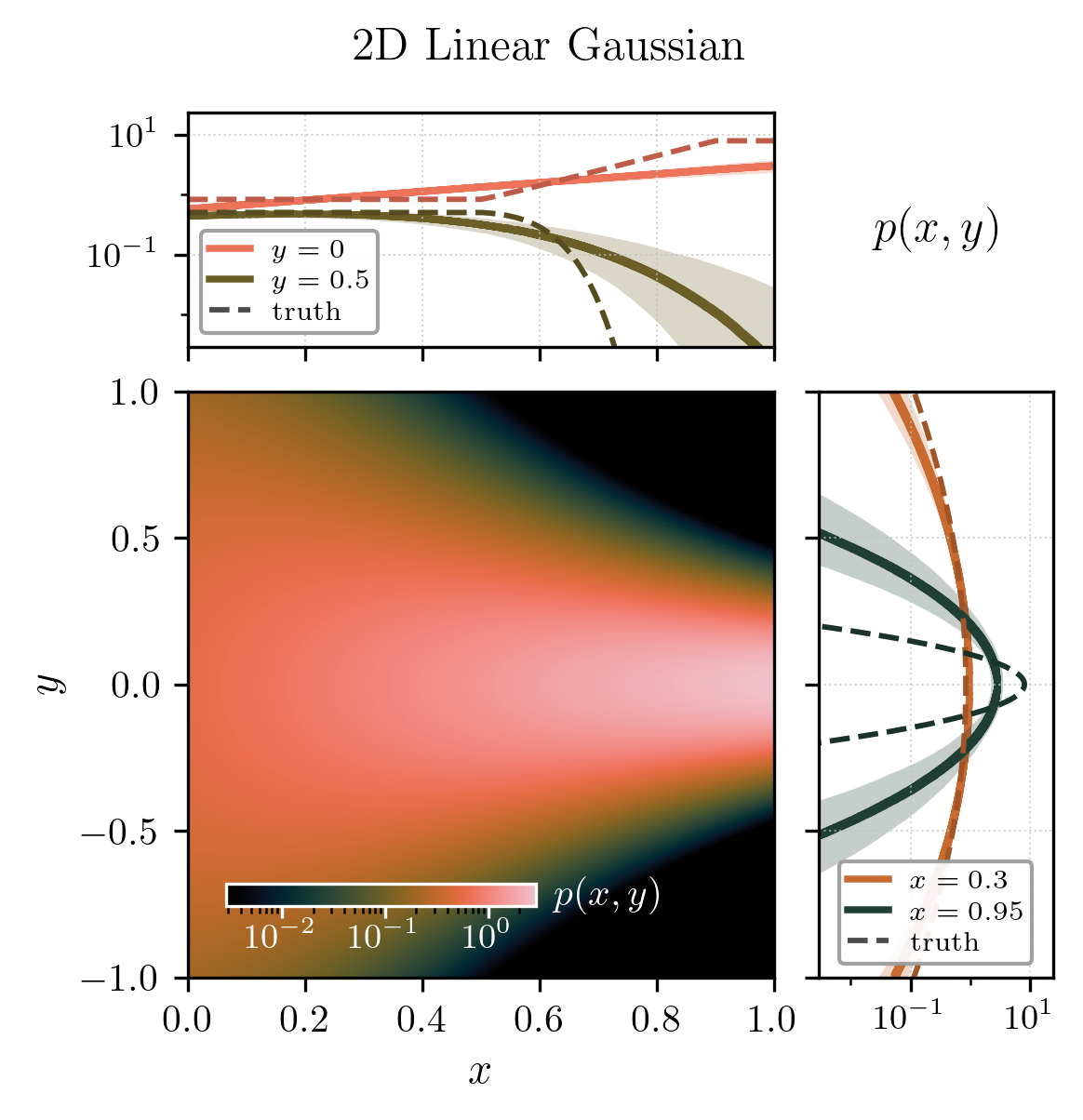} \hfill
    \includegraphics[width=0.48\linewidth]{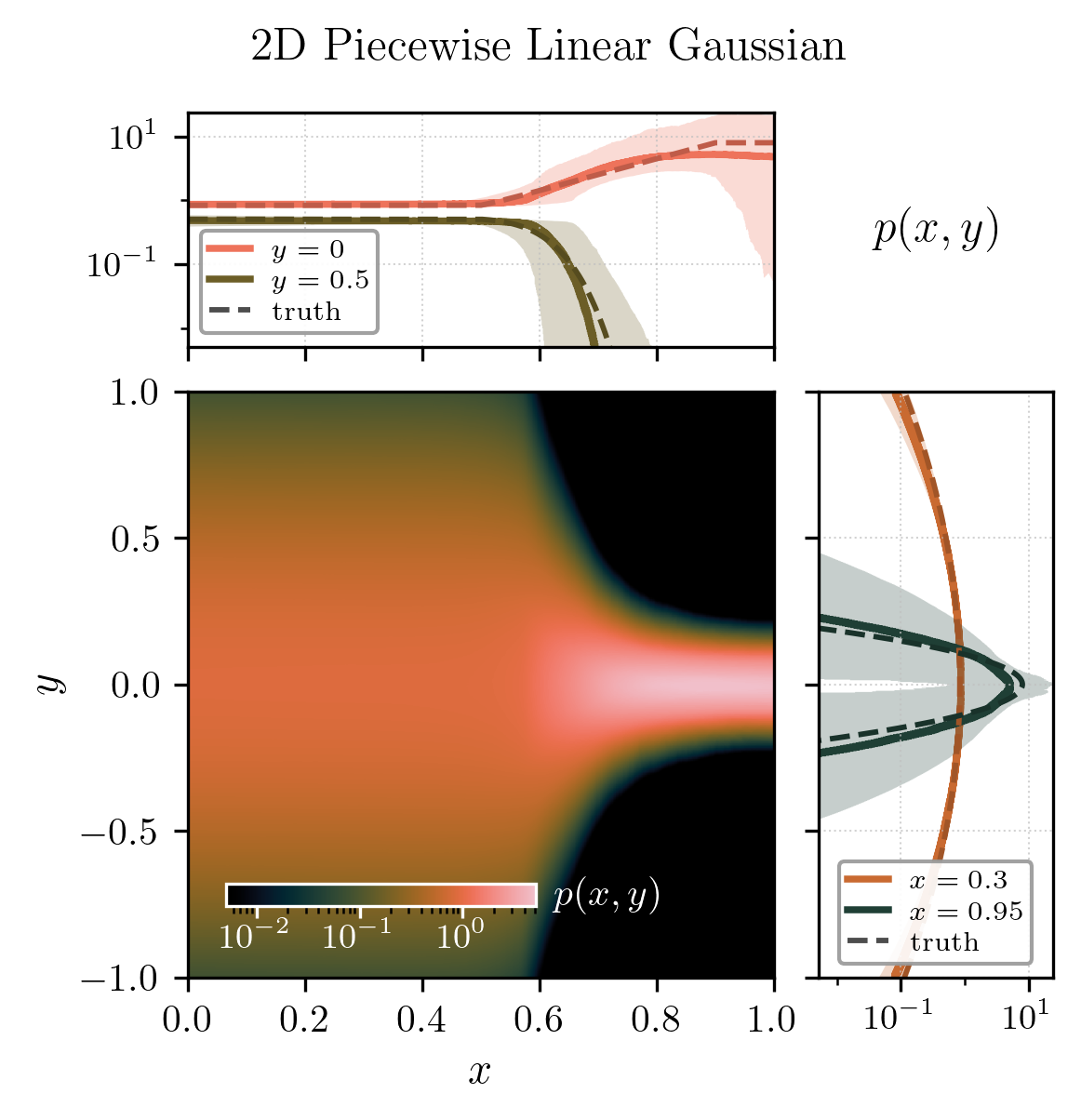}
    \includegraphics[width=0.48\linewidth]{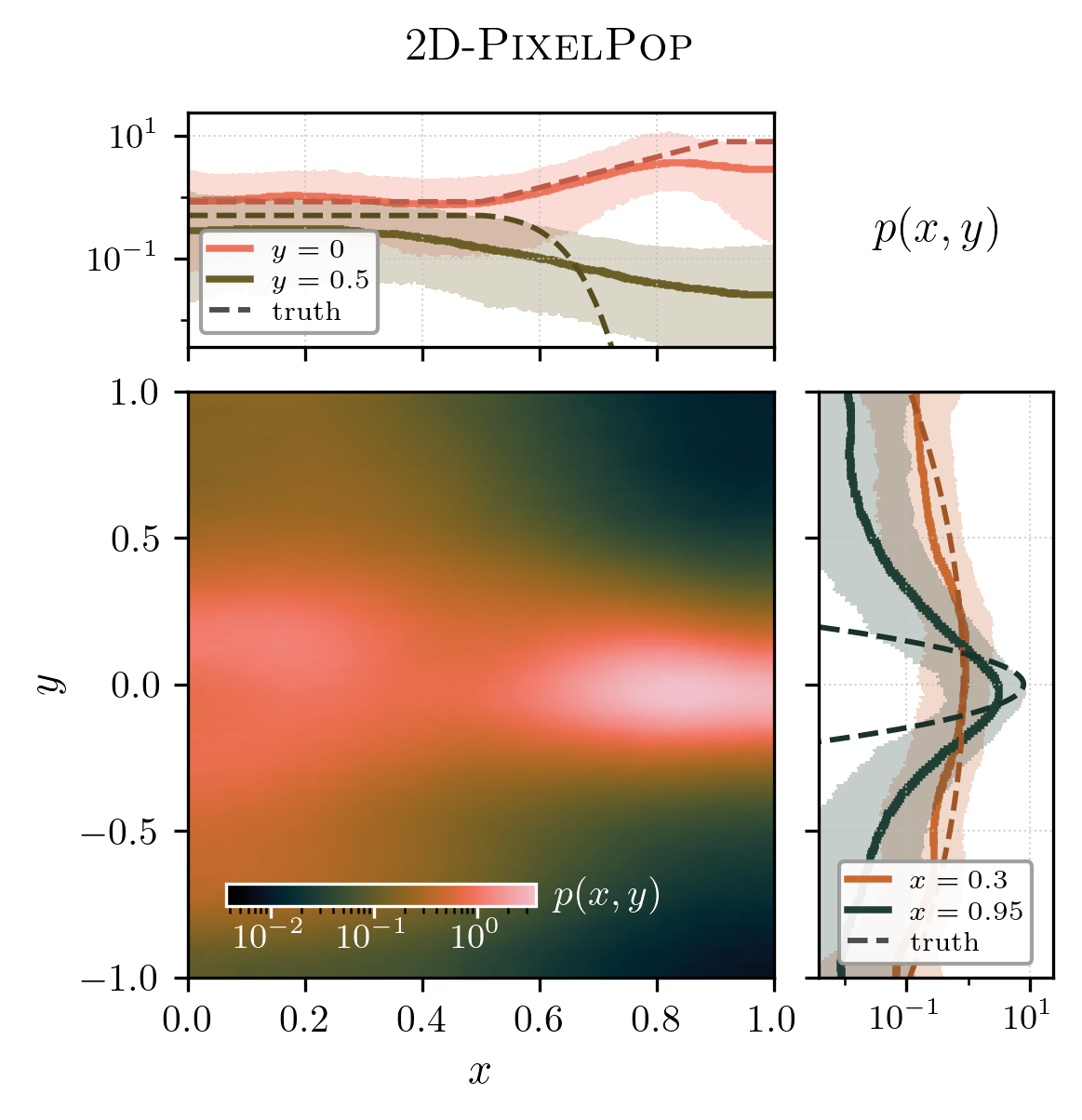} \hfill
    \includegraphics[width=0.48\linewidth]{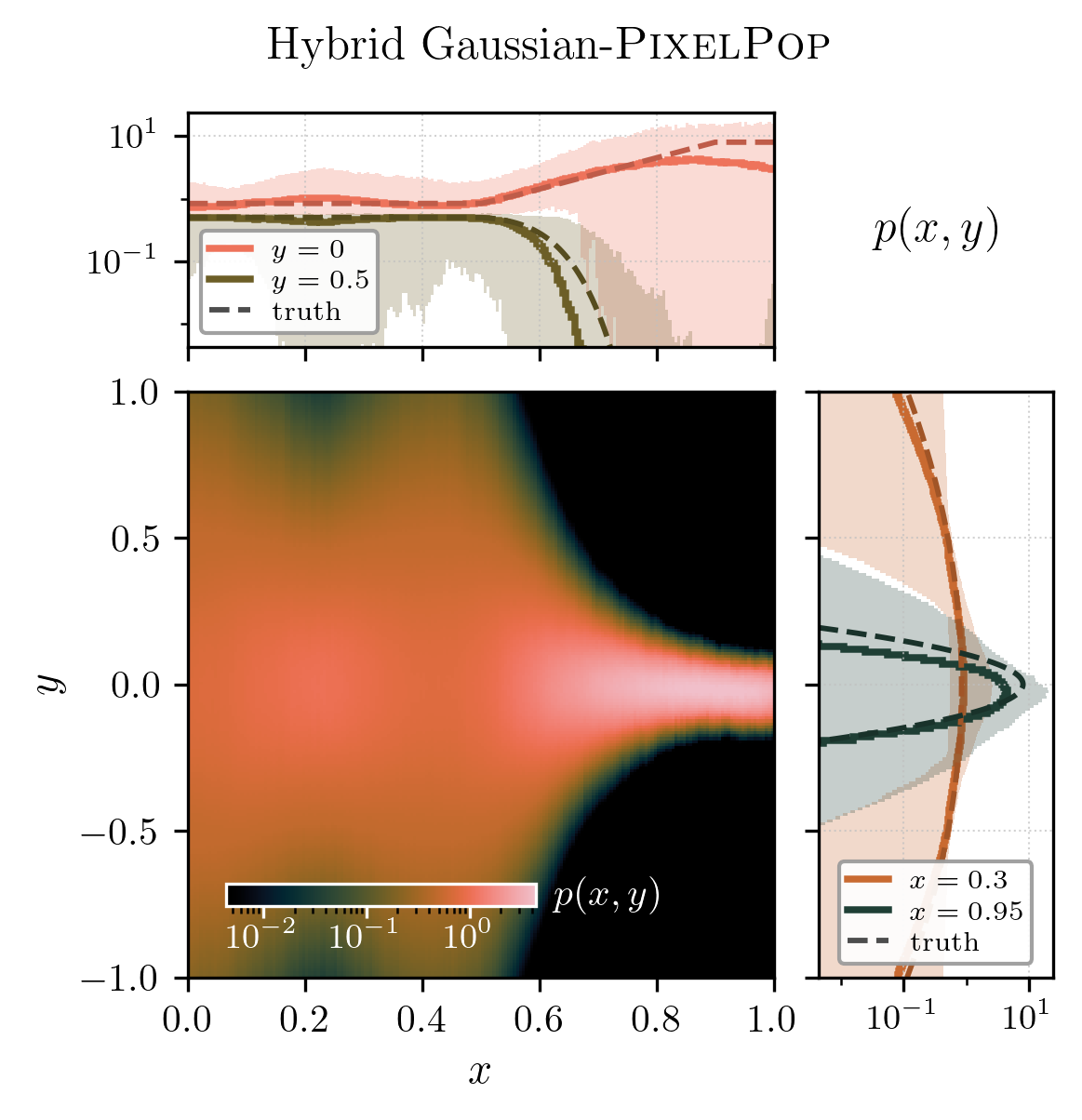}
    \caption{Two dimensional population distributions recovered using the four models shown in Fig.~\ref{fig:2D_mu_sigma_vs_x} on a 300 event catalog drawn from the underlying population in Eq.~\eqref{eq: two d true population}.
    Each quadrant contains results from one model; the left-hand column shows models that do not accurately recover the underlying correlation between $x$ and the standard deviation of $y$, while the right-hand column shows models that do. 
    Within each quadrant, the central panel contains the median inferred two-dimensional $p(x, y)$, while medians and 90\% CIs for slices along fixed $y=\{0, 0.5\}$ and $x=\{0.3, 0.95\}$ are shown in the upper and right-hand panels, compared to the truth (dashed lines).}
    \label{fig:joint_and_marginal_2D}
\end{figure*}

In the central panel of Fig.~\ref{fig:2D_mu_sigma_vs_x}, we compare the mean and standard deviation of the conditional $y$ distribution as a function of $x$ inferred by the 2D Linear Gaussian and 2D-\PixelPop models.
The recovered marginal and joint probability distributions for $x$ and $y$ themselves can be found in the left-hand column of Fig.~\ref{fig:joint_and_marginal_2D}.
Both population models precisely and accurately recover the (non-evolving) mean of $y$ at all values of $x$, and identify the general trend that the standard deviation of $y$ decreases as $x$ increases. However, both fail to infer the exact structure of the correlation, as explained in more detail below.

The 2D Linear Gaussian model is deliberately unable to capture the underlying non-linear evolution of $\mathrm{std}[y\,|\,x]$, and is instead designed to identify leading order trends in the broadening of $p(y\,|\,x)$.
For our particular simulated population, the 2D Linear Gaussian model overestimates the standard deviation at $x\lesssim 0.2$ and $x\gtrsim0.65$, and underestimates it in between. 
However, it exactly recovers the standard deviation \textit{averaged} over $x$: the underlying population has $\langle \mathrm{std}[y\,|\,x]\rangle = 0.3$ and the model finds $\langle\mathrm{std}[y\,|\,x] \rangle = 0.30^{+0.03}_{-0.03}$.
Presumably if the true underlying distribution were to fall within its allowed prior morphology, the model would recover the correct moments at all points in parameter space (as we discuss in Sec.~\ref{sec:better_priors} and show in the right-most column of Fig.~\ref{fig:2D_mu_sigma_vs_x}).
However, in the more realistic scenario where we mis-specify the correlation between $\mathrm{std}[y]$ and $x$, our choice of strongly-parametrized model recovers the correct moments only when averaged over latent dimensions. 

The 2D-\PixelPop model also accurately infers the average standard deviation of $y$, finding $\langle\mathrm{std}[y\,|\,x] \rangle = 0.32^{+0.08}_{-0.07}$. 
Moreover, its performance surpasses the functional restrictions of the 2D Linear Gaussian model, allowing it to identify the qualitative morphology of constant-decreasing-constant width.
In certain regions of $x$, the 2D-\PixelPop model also quantitatively recovers the correct standard deviation, such as at small $x$, where the $y$ distribution is broad.
However, \textbf{at $x\to 1$, where the $y$ distribution narrows, the standard deviation is overestimated}, with an inferred value larger than that found by the 2D Linear Gaussian model.

That the flexible 2D-\PixelPop model cannot recover the standard deviation as the distribution narrows is puzzling. 
We consider potential sources of this bias, related to the kernel specification of the 2D-\PixelPop Mat\'ern prior. 
The prior uses a \textit{stationary} kernel, meaning it employs \textit{universal metaparameters}: an over-all field variance, length scales in $x$ and $y$, and smoothness (see Fig.~1 of \citet{Heinzel:2026}). 
We posit that in Fig.~\ref{fig:2D_mu_sigma_vs_x}, these kernel parameters may be measured to match the observed distribution in the broad, relatively flat region at small $x$, which then yields a poor fit to the data in the narrow region at $x\to1$.
To test the impact of kernel-level bias, we simulate a similar population to Eq.~\eqref{eq: two d true population} but with a non-evolving standard deviation, $\sigma_y(x) = 0.05$.
When we jointly infer the kernel metaparameters along with the bin heights (as done in Fig.~\ref{fig:2D_mu_sigma_vs_x}), we observe no biases in the recovered moments at any value of $x$ for the narrow, constant $\sigma_y(x)$ population. 
If we \textit{do not} jointly infer the metaparameters, instead fixing them to the posterior median from the correlated population (i.e., a deliberately poor fit to the narrow $y$-regime), bias emerges and the standard deviation is over-estimated (Fig.~\ref{fig: pixelpop 2D why bias} in App.~\ref{app:more_results_2D}).
However, the degree of bias from kernel misspecification alone does not match the extent seen in Fig.~\ref{fig:2D_mu_sigma_vs_x}.
We therefore hypothesize that additional field-level correlation along $x$ may be at play. 
The Mat\'ern prior assumes there is some correlation length scale along the $x$ direction. 
Given a broad $y$ distribution at small $x$, the correlation along $x$ enforces that, nearby, the distribution should remain similarly broad in $y$. The narrowing of the true population may be too rapid for the model to adjust.

\vspace{-10pt}

\section{Model what you want to measure}
\label{sec:better_priors}

In the preceding sections, we have shown that reconstructing a population feature (e.g., the standard deviation) from a model not designed to estimate it can yield biased results, even---and sometimes especially---when the model is highly flexible.
To avoid unintended consequences of induced priors, we therefore advocate for directly modeling and placing priors on population features of interest when possible.
In practice, implementing such priors can be difficult, especially for weakly-parametrized models which may not be directly expressible in terms of the astrophysical features one is trying to probe.
We present two possible solutions.
First, in one dimension, we directly place a prior on the population standard deviation for the binned model.
Second, in two dimensions, we measure the first two moments of a source parameter $y$ as a function of $x$ using a Gaussian model for $p(y \,|\, x)$, as in Sec.~\ref{sec:toy_models_2D}, but with some \textit{flexible functional form} for $\mu_y(x)$ and $\sigma_y(x)$. 
This \textit{hybrid} approach both guarantees robust moment inference \textit{and} allows for the Gaussian parameters to arbitrarily vary across parameter space~\cite{Heinzel:2023hlb,Flanagan:2026ayy,Callister:2026llp,Heinzel:2026bqm}.

\begin{figure}
    \centering
    \includegraphics[width=\linewidth]{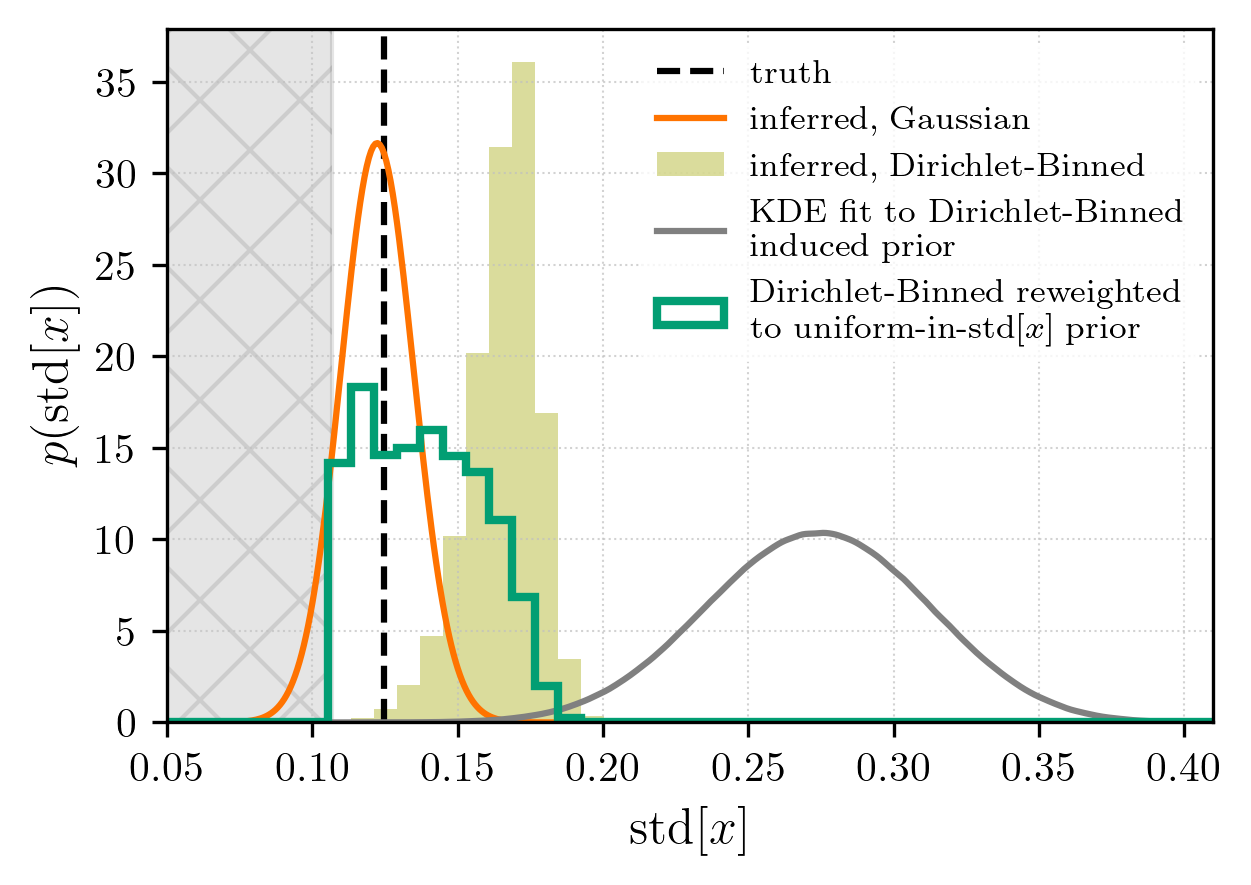}
    \caption{Standard deviation of the 300 event Skewnormal catalog from Sec.~\ref{sec:toy_models_1D} as inferred by a binned model with $\Nbins=10$ under Dirichlet priors on bin heights (filled light green) and uniform priors in $\mathrm{std}[x]$ (empty dark green). The latter is obtained by reweighting the former using a Gaussian KDE fit to the induced prior (gray line). 
    The uniform-in-$\mathrm{std}[x]$  prior shifts the posterior to encompass the truth (black dashed), although with less precision than the Gaussian model (orange), included for illustrative comparison. Limited posterior samples prevent us from probing $\mathrm{std}[x]\lesssim 0.1$ for the binned model (gray hashed region).}
    \label{fig:binned_reweighting}
\end{figure}

Figure \ref{fig:binned_reweighting} shows results from directly incorporating a prior on a targeted feature in a fully weakly-parametrized model, applied to a simple one-dimensional case.
We first use the Dirichlet-Binned model with $N_{\rm bins}=10$ to recover the Skewnormal catalog from Sec.~\ref{sec:toy_models_1D}.
We compute a Gaussian kernel density estimate (KDE) of the induced prior on the standard deviation of $x$ using $5 \times 10^6$ samples from the Dirichlet-Binned prior.
The KDE is then used to reweight the Dirichlet-Binned result to a uniform-in-standard-deviation prior, resulting in a posterior on std$[x]$ that encompasses the truth.
In this example, at std$[x]\lesssim 0.1$, the reweighting scheme fails due to lack of posterior samples. 
Analogous approaches for inferring population features remain technically challenging in multiple dimensions and/or when the posterior bulk falls even more substantially in the tails of the induced prior. 
We leave such explorations for future study.

Placing priors on features of interest with weakly-parametrized models is not the only way to robustly measure a desired population-level quantity.
One could also use a hybrid modeling approach, which we now explore with a two dimensional example.
To first establish a point of comparison for hybrid models, we explore a best-case scenario in which we re-analyze the population in Eq.~\eqref{eq: two d true population} using a fully strongly-parametrized approach absent any model misspecification.
We again describe $\mu_y(x)$ as a linear function, but instead model $\log\sigma_y(x)$ as a piecewise linear function, matching the functional form of the true underlying population: constant between $x\in [0,x_{1}]$, linearly evolving between $x\in (x_{1}, x_{2}]$, and again constant between $x\in (x_{2}, 1]$ .
We infer $x_1$ and $x_2$, along with the values of $\log\sigma_y(x)$ at $x=0, 1$.
This particular functional form (the ``2D Piecewise Linear Gaussian" model, for short) is inspired by \citet{Hussain:2026mxk}, where they use an analogous expression to model the mixing fraction between BBHs in different subpopulations.
As seen in the right-hand column of Fig.~\ref{fig:2D_mu_sigma_vs_x}, this tailored model accurately finds the true standard deviation of $y$ for all $x$.
It yields very precise constraints at $x\sim 0$, where $p(y \,|\, x)$ is broad, and the precision decreases as $x\to 1$.

In real life, we of course do not know \textit{a priori} the functional form of the true underlying population.
As such, we turn to a hybrid approach to measure population moments: we again model $p(y \,|\, x) = \mathcal{N}(y  \,|\, \mu_y(x), \sigma_y(x))$, but now with $\mu_y(x)$ and $\log \sigma_y(x)$ as one-dimensional \PixelPop-Binned distributions.
Relative to the standard kernel priors used in Secs.~\ref{sec:toy_models_1D} and \ref{sec:toy_models_2D}, we here opt for a narrower prior on the overall variance of the field: for the marginal field variation amplitude $s$, the prior is $\pi(\ln s)=\mathcal{N}(-1, 1)$ instead of mean 0. 
{\bfseries The hybrid Gaussian-\PixelPop model correctly recovers the rapid narrowing of the two-dimensional distribution}, where the standard 2D-\PixelPop model fails (Fig.~\ref{fig:2D_mu_sigma_vs_x}).
Compared to the tailored, strongly-parametrized 2D Piecewise Linear Gaussian model, the Gaussian-\PixelPop model is over-all less precise (broader 90\% CIs on moments), except for the standard deviation at $x\to1$, where the two models are comparably uncertain.
Inferred marginal and joint distributions for $x$ and $y$ under both models are shown in the right-hand column of Fig.~\ref{fig:joint_and_marginal_2D}.
Additionally, we find that the Gaussian-\PixelPop model correctly measures moments even under mis-specification, i.e., where the underlying $p(y\,|\,x)$ is non-Gaussian (Fig.~\ref{fig: truth U pixelpop 2D nobs 300 vs semi-par Gaussian pixelpop} in App.~\ref{app:more_results_2D}).

\section{Conclusions}
\label{sec:conclusions_and_caveats}

\begin{table*}
    \centering
    \caption{Guidance for when to use strongly-parametrized models versus weakly-parametrized models.}
    \label{tab:summary}
    \begin{tabular}{ll}
        \hline
        \textbf{Example use cases} & \textbf{Guidance} \Tstrut\Bstrut \\
        \hline
         & \\[-3ex]
        \parbox[t]{0.3\textwidth}{\raggedright \setlength{\parindent}{0pt}
            Measuring moments in one dimension
        } &
        \parbox[t]{0.65\textwidth}{\justifying \setlength{\parindent}{0pt}
            Use a Gaussian model to infer the mean and standard
            deviation of the population, or corresponding maximum
            entropy distributions for higher-order moments.
        } \\
         & \\[-3ex]
        \parbox[t]{0.3\textwidth}{\raggedright \setlength{\parindent}{0pt}
            Measuring moments correlated with other parameters
        } &
        \parbox[t]{0.65\textwidth}{\justifying \setlength{\parindent}{0pt}
            Use a hybrid approach where the moments of a maximum
            entropy distribution are allowed to vary with a flexible
            model, such as \PixelPop-Binned.\
        } \\
         & \\[-3ex]
        \parbox[t]{0.3\textwidth}{\raggedright \setlength{\parindent}{0pt}
            Constraining arbitrary distribution morphologies
        } &
        \parbox[t]{0.6\textwidth}{\justifying \setlength{\parindent}{0pt}
            For constraining the general shape of a distribution,
            use weakly-parametrized models, such as the
            \PixelPop-Binned model. For targeting specific
            morphologies, use tailored strongly-parametrized models.
        } \\
        & \\[-2ex]
        \hline\hline\Tstrut
    \end{tabular}
\end{table*}

In this work, we have compared the performance of strongly-parametrized Gaussian models and weakly-parameterized binned models when inferring population features, focusing on the first two underlying moments of a distribution. 
We have shown that, as a maximum-entropy distribution, the Gaussian model guarantees robust inference of the first two moments, while the performance of binned models is prior driven.
Some priors on bin heights lead to accurate moment inference while also recovering the correct distribution shape holistically, including in the tails (such as the Mat\'ern field prior used in the \PixelPop-Binned model), while other choices induce priors on the moments that can heavily bias their inference (such as Dirichlet priors).
Moreover, priors that function well in one-dimension need not produce robust moment inference in higher dimensions: we show that the Mat\'ern field prior can lead to biased moment recovery in two dimensions due to assumptions about stationarity and correlation.

Accordingly, we advocate for modeling what you want to measure, such as by placing priors directly onto quantities of interest when possible. 
For the first two moments, a successful example of this approach in one dimension is reweighting the Dirichlet-Binned result to a uniform-in-standard-deviation prior.
In two dimensions, we find success using a Gaussian model with a mean and standard deviation described by the \PixelPop-Binned distribution, a hybrid model which accurately estimates moments across our full test parameter space, including where the standard 2D-\PixelPop model fails. 

Directly placing priors on all quantities of interest is not always possible, especially in high dimensional problems focusing on measuring many correlated parameters simultaneously (for example, constraining the neutron star equation of state).
In such cases, it nonetheless remains important to understand and quantify the impact of induced priors on inferred population features.
Generally, robust inference does not necessitate placing a \textit{flat} (or otherwise agnostic) prior on all quantities of interest, but rather requires that one assesses the impacts of prior choices on downstream astrophysical conclusions.

Due to heightened model-driven extrapolation, we particularly caution against deriving population minima (or proxies such as first percentiles) from models which are not designed to estimate those quantities. 
Population extrema are often sensitive to modeling choices: we find that a mis-specified distribution in the bulk can propagate to biases in the inferred tail percentiles.
In contrast, flexible models that correctly fit the shape in the bulk are more likely to match tail percentiles (e.g., Fig.~\ref{fig:skewnorm_demo}, Fig.~\ref{fig:demo_more_pops}). 
Ultimately a moment-matching generalization of the Gaussian framework for mean and variance inference could inform ``optimal'' models for inferring tail percentiles, though any such method should avoid the known problems around sharp truncations \cite[e.g.,][]{Fishbach:2019ckx}.

The toy models explored in this work were inspired by the marginal $\chieff$ and joint $\chieff$-$q$ distributions inferred from GWTC-5.0 in Ref.~\cite{GWTC5_RP}.  
Their weakly-parametrized binned models recovered broader $\chieff$ distributions than the strongly-parametrized Gaussian~\cite{Miller:2020zox} or Skewnormal~\cite{Banagiri:2025dxo} models; in the case of the $\chieff$ distribution at $q\sim1$, the inferred population standard deviations were entirely discrepant. 
For their binned models, Ref.~\cite{GWTC5_RP} used a previous version of \PixelPop, which employed a conditional auto-regressive (CAR) process as the basis for the bin height prior~\cite{Heinzel:2024jlc}, rather than a Mat\'ern Gaussian process over continuous fields~\cite{Heinzel:2026}. 
Our findings add context to the prior-driven nature of the GWTC-5.0 discrepancies: as also suggested in App.~C of Ref.~\cite{GWTC5_RP}, the CAR prior induces a wider prior on the population standard deviation than strongly-parametrized models (and, as identified here, the Mat\'ern prior).
We also find that, in two dimensions, both the strongly-parametrized 2D Linear Gaussian model and weakly-parametrized 2D-\PixelPop model mis-estimate the width of narrow population features, with the latter finding broader distributions than the former.
We therefore caution against strict numerical interpretation of the GWTC-5.0 findings regarding the width of $\chieff$, and instead advocate for focusing on the emergent qualitative trend first identified in \citet{Callister:2021fpo}: BBHs with unequal masses have a broader $\chieff$ distribution than those with equal masses.

By design, our work has focused on simple toy problems: we use demonstrative case studies to build intuition about the behaviors of different categories of commonly-used population models.
The exact way in which findings based on Gaussian single-event likelihoods will extend to realistic GW likelihoods---which can be highly non-Gaussian and include multi-dimensional correlational structure---remains to be studied, although past work suggests that Gaussian measurement uncertainty is a best case scenario \cite[e.g.,][]{Miller:2026buq}.
Moreover, our analyses only focused on estimating the first two moments of an underlying distribution. 
We are in the process of extending to higher moments with inference using maximum entropy distributions, as well as incorporating selection effects into the maximum entropy schema.

In summary, the type of population model one should use depends on the question one is trying to answer.
Given our findings, we provide practical guidance about when to use strongly-parametrized models versus weakly-parametrized models in Table \ref{tab:summary}.
Flexibility is not always synonymous with accuracy when it comes to modeling the gravitational-wave source population; understanding the impacts of our modeling choices remains crucial for both strongly-parametrized and weakly-parametrized functions.


\section*{Author contributions}
\vspace{-10pt}

This work originated from discussions between all authors about preliminary analyses conducted by S.J.M.~and J.H., with A.M.F. suggesting the preparation of a manuscript. 
S.J.M.~wrote the majority of the manuscript text, ran the strongly-parametrized and Dirichlet-Binned models, and made Figs.~\ref{fig:box_and_whisker}, \ref{fig:binned_reweighting}, \ref{fig:selection_bias}, \ref{fig:demo_more_pops}, \& \ref{fig:varying_sigma_meas}.
J.H.~interpreted results in the context of maximum entropy distributions and explored their moment matching guarantees, performed the \PixelPop inferences, made Figs.~\ref{fig: pixelpop vs gaussian info rich catalog}, \ref{fig: pixelpop 2D high info}, \ref{fig: pixelpop 2D why bias}, \& \ref{fig: truth U pixelpop 2D nobs 300 vs semi-par Gaussian pixelpop}, and wrote some of the related text.
S.J.M.~and J.H.~jointly made Figs.~\ref{fig:skewnorm_demo}, \ref{fig:2D_mu_sigma_vs_x}, \& \ref{fig:joint_and_marginal_2D}.
A.M.F.~helped steer the direction and scope of the project, and consulted on analysis decisions and presentation.
S.A.-L.~contributed to the initial discussions that motivated the project and to scientific discussions throughout its development.

\vspace{-10pt}


\section*{Data availability}
\vspace{-10pt}

Code to generate all data and make all figures is available on Github at Ref.~\cite{github_release}.

\vspace{-10pt}


\section*{Artificial intelligence usage}
\vspace{-10pt}

We used Claude Opus 5.5 for help in designing the scripts for running some of the \PixelPop analyses and for writing \textsc{matplotlib} \cite{matplotlib} scripts for some plots (e.g., baselines for Figs.~\ref{fig:2D_mu_sigma_vs_x} \& \ref{fig:joint_and_marginal_2D}, which were then edited by authors).
Claude Sonnet 5.5 was additionally used to check for mathematical errors in App.~\ref{app:analytic_L_optimization}.
No artificial intelligence was used to produce any of the text in this paper.

\vspace{-10pt}


\acknowledgements
\vspace{-10pt}

This work was made possible thanks to conversations with many people. 
In particular, we would like to thank Katerina Chatziioannou, Reed Essick, Salvatore Vitale, Matthew Mould, Will Farr, and Max Isi for insightful discussions and feedback.
We additionally thank Tom Callister for serving as our internal LVK reviewer.

S.J.M.~is supported by NASA through the Hubble Fellowship Program (grant HST-HF2-51613.001-A) awarded by the Space Telescope Science Institute, which is operated by the Association of Universities for Research in Astronomy, Inc., under NASA contract NAS5-26555.
S.A.-L. is supported by the Andrei Sakharov Physics fellowship fund at MIT. 
The Flatiron Institute is a division of the Simons Foundation.
The authors are grateful for LIGO Laboratory computing resources, funded by the National Science Foundation Grants PHY-0757058 and PHY-0823459.

Software: \textsc{numpy}~\cite{numpy}, \textsc{scipy}~\cite{scipy}, \textsc{matplotlib}~\cite{matplotlib}, \textsc{h5py}~\cite{h5py}, \textsc{h5ify}~\cite{h5ify}, \textsc{seaborn}~\cite{seaborn}, \textsc{cmasher}~\cite{cmasher}, \textsc{jax}~\cite{jax}, \textsc{numpyro}~\cite{numpyro1,numpyro2}, \textsc{emcee}~\cite{emcee}.

\appendix
\onecolumngrid

\section{Derivations of analytic likelihoods}
\label{app:analytic_L_derivations}

In this Appendix, we derive expressions for the hierarchical likelihoods used in Sec.~\ref{sec:toy_models_1D}, all of which can be computed analytically given a catalog instantiation. 

\subsection{Delta function single-event likelihoods}
\label{subapp:analytic_L_derivations_delta_likelihoods}

In Sec.~\ref{subsec:motivating_example_delta_likelihoods}, we take the limit of zero event-level measurement uncertainty, under which each single-event likelihood becomes a delta function at the observed value $\xmaxL$.
We use the ``obs" superscript to indicate that (even absent measurement uncertainty) the distribution of true underlying $x$ values is not equivalent to the observed distribution of $x$ values, due to selection effects. 
For an underlying population $p(x\mid \Lambda_{\rm true})$ characterized by parameters $\Lambda_{\rm true}$,
\begin{equation}
    x_i \sim p(x\mid \Lambda_{\rm true})~,  \qquad\qquad \xmaxL \sim p_{\rm obs}(x\mid \Lambda_{\rm true})~,  \qquad\qquad
    p_{\rm obs}(x\mid \Lambda_{\rm true}) \propto \Pdet(x) \,p(x\mid \Lambda_{\rm true})~.
\end{equation}
In the zero measurement uncertainty limit, the hierarchical likelihood  given a population \textit{model} $p(x\mid \Lambda)$---which may or may not take the same functional form as $p(x\mid \Lambda_{\rm true})$---simplifies as follows:
\begin{align}
    \mathcal{L}(\vec d \mid\Lambda) 
    & ~=~ \xi(\Lambda)^{-\Nobs} \times \prod_{i=1}^{\Nobs}\int \delta(x-\xmaxL) \,p(x \mid \Lambda) \, dx ~=~ \xi(\Lambda)^{-\Nobs} \times \prod_{i=1}^{\Nobs} p(\xmaxL \mid \Lambda)~.
    \label{eqn:hL_no_meas_uncert_appx}
\end{align}
For our chosen linear detection probability, $\Pdet(x) = m(x-a)$, the corresponding detection efficiency is
\begin{equation}
    \xi(\Lambda) =  m \int (x-a)\,p(x\mid \Lambda)\,dx.
\end{equation}
Under the Gaussian population model (Eq.~\ref{eqn:gaussian_PDF}), we obtain
\begin{equation}
    \xi(\mu, \sigma) = \int m(x-a) \,\mathcal{N}(x \mid \mu, \sigma) \, dx~=~ m(\mu-a)~. \nonumber
\end{equation}
Correspondingly, the hierarchical likelihood is
\begin{equation}
    \boxed{
        \mathcal{L}(\vec d \mid \mu, \sigma) = \big[\,m(\mu-a)\,\big]^{-\Nobs}
        \times
        \prod_{i=1}^{\Nobs}{\mathcal{N}(x_i\mid \mu, \sigma)}
    } ~.
    \label{eqn:hL_gaussian_with_Pdet_no_sig_meas}
\end{equation}
For the binned population model (Eq.~\ref{eqn:binned_PDF}), the detection efficiency is
\begin{multline}
    \xi(\vec h, \vec b) =  \int m(x-a) \,p(x \mid \vec h, \vec b) \, dx~= m \int (x-a) \sum_{k=1}^{\Nbins} \left[ h_k \,I_{[b_{k-1}, b_k)}(x) \right]\, dx \nonumber \\
    =~ m \sum_{k=1}^{\Nbins} h_k \int_{b_{k-1}}^{b_k} x \, dx - ma ~=~ \frac{m}{2} \sum_{k=1}^{\Nbins} h_k (b_{k}^2 - b_{k-1}^2) - ma  \nonumber 
\end{multline}
and the product over single-event likelihoods in Eq.~\eqref{eqn:hL_no_meas_uncert_appx} is
\begin{align}
    \prod_{i=1}^{\Nobs} p(\xmaxL \mid \vec h, \vec b) = \prod_{i=1}^{\Nobs} \sum_{k=1}^{\Nbins} h_k \,I_{[b_{k-1}, b_k)}(\xmaxL) = \prod_{k=1}^{\Nbins} (h_k)^{n_k}  \nonumber 
\end{align}
where $n_k$ is the number of events with $\xmaxL\in [b_{k-1}, b_k)$.
The hierarchical likelihood is then
\begin{equation}
    \boxed{
        \mathcal{L}(\vec d \mid \vec h, \vec b)  = \left[\,\frac{m}{2} \sum_{k=1}^{\Nbins} h_k (b_{k}^2 - b_{k-1}^2) - ma \,\right]^{-\Nobs} \hspace{-10px}\times \prod_{k=1}^{\Nbins}
        (h_k)^{n_k} 
    }~.
    \label{eqn:hL_binned_with_Pdet_no_sig_meas}
\end{equation}
Both Eq.~\eqref{eqn:hL_gaussian_with_Pdet_no_sig_meas} and Eq.~\eqref{eqn:hL_binned_with_Pdet_no_sig_meas}  can be computed analytically given $\{x_i\}$, $m$, and $a$.
We optimize these likelihoods to obtain $\maxL$ parameters in App.~\ref{app:analytic_L_optimization}.

\subsection{Gaussian single-event likelihoods, no selection effects}
\label{subapp:analytic_L_derivations_gaussian_likelihoods}

In Sec.~\ref{subsec:motivating_example_gaussian_likelihoods}, we assume Gaussian-distributed single-event likelihoods with constant $\sigmameas$ and no selection effects. 
For a general population model $p(x\mid \Lambda)$, the hierarchical likelihood is then 
\begin{align}
    \mathcal{L}(\vec d \mid\Lambda) 
    & = \prod_{i=1}^{\Nobs}\int \mathcal{N}(x \mid \xmaxL, \sigmameas) \,p(x \mid \Lambda) \, dx \nonumber
\end{align}
where $\xmaxL \sim \mathcal{N}(x \mid x_i, \sigmameas)$ and $x_i \sim p(x\mid \Lambda_{\rm true})$. 
For the Gaussian population model (Eq.\,\ref{eqn:gaussian_PDF}), 
\begin{align}
    \mathcal{L}(\vec d \mid\mu,\sigma) 
    & = \prod_{i=1}^{\Nobs}\int \mathcal{N}(x \mid \xmaxL, \sigmameas)\, \,\mathcal{N}(x \mid \mu, \sigma) \, dx \nonumber~.
\end{align}
Solving the integral of the product of Gaussians yields
\begin{equation}
    \boxed{
        \mathcal{L}(\vec d \mid \mu, \sigma)  \propto \prod_{i=1}^{\Nobs} \mathcal{N}\left(\xmaxL \mid \mu, \sqrt{\sigma^2+\sigmameas^2}\,\right)
    }~.
    \label{eqn:mu_sig_likelihood_analytic}
\end{equation}
In the limit of $\Nobs\to\infty$, Eq.~\eqref{eqn:mu_sig_likelihood_analytic} will recover the true underlying distribution mean and standard deviation (c.f., App~\ref{subapp:analytic_L_optimization gaussian} for limit of $\sigmameas\to0$).
If $\sigmameas$ were to be a function of the source parameters $x$, then the estimate would become biased, as the product in Eq.~\eqref{eqn:mu_sig_likelihood_analytic} would be ``weighted" by $\sigma_{\mathrm{meas},i}$.
For the binned population model (Eq.~\ref{eqn:binned_PDF}), 
\begin{equation}
    \mathcal{L}(\vec d \mid\vec h,\vec b) 
    = \prod_{i=1}^{\Nobs}\int \mathcal{N}(x \mid \xmaxL, \sigmameas)\, \sum_{k=1}^{\Nbins} h_k \,I_{[b_{k-1}, b_k)}(x) \, dx
    = \prod_{i=1}^{\Nobs} \sum_{k=1}^{\Nbins} h_k \int_{b_{k-1}}^{b_k} \mathcal{N}(x \mid \xmaxL, \sigmameas)\, dx \nonumber~.
\end{equation}
Evaluating the integral above, we define an $\Nobs \times \Nbins$ matrix $B_{ik}$, constructed from the bin edges $\vec b$ and the maximum likelihood values for each event in the observed catalog $\{\xmaxL \}$:
\begin{equation}
    B_{ik} = \Phi(b_k \mid \xmaxL, \sigmameas)
    - \Phi(b_{k-1} \mid \xmaxL, \sigmameas),
\label{eqn:binned_model_matrix}
\end{equation}
where $\Phi$ is the normal CDF given in Eq.~\eqref{eqn:gaussian_CDF}.
Then, we can express the hierarchical likelihood simply as
\begin{equation}
    \boxed{
        \mathcal{L}(\vec d \mid \vec h, \vec b)  \propto \prod_{i=1}^{\Nobs} \sum_{k=1}^{\Nbins}  B_{ik} h_k
    }~.
    \label{eqn:bins_likelihood_analytic}
\end{equation}
Both Eq.~\eqref{eqn:mu_sig_likelihood_analytic} and Eq.~\eqref{eqn:bins_likelihood_analytic} can be computed analytically given $\{\xmaxL\}$ and $\sigmameas$.

\section{Optimization of analytic likelihoods}
\label{app:analytic_L_optimization}

In Sec.~\ref{subsec:motivating_example_delta_likelihoods}, we report maximum likelihood values of the population mean and standard deviation as inferred with the Gaussian and binned models in the limit of $\sigmameas\to 0 $. 
We analytically optimize the hierarchical likelihood under each model in this Appendix.
We start with the natural logarithm of the generic likelihood in the $\sigmameas \to 0$ limit, Eq.~\eqref{eqn:hL_no_meas_uncert_appx}:
\begin{equation}
    \ln \mathcal{L}(\vec d \mid\Lambda) 
    ~= -\Nobs \ln\xi(\Lambda) +  \sum_{i=1}^{\Nobs} \ln p(\xmaxL \mid \Lambda)~.
    \label{eqn:log_hL_no_meas_uncert_appx}
\end{equation}
To find the values of $\Lambda$ at which the above log likelihood is maximized, we set its derivative with respect to $\Lambda$ to zero. 

\subsection{Optimizing the Gaussian population model}
\label{subapp:analytic_L_optimization gaussian}

Starting with the Gaussian population model with no selection effects (in which case $x_i = \xmaxL$), we obtain a log likelihood of
\begin{equation}
    \ln \mathcal{L}(\vec d \mid\mu,\sigma) 
    ~= \sum_{i=1}^{\Nobs} \ln \mathcal{N}(x_i \mid \mu,\sigma)~ = -\frac{1}{2} \Nobs \ln(2\pi\sigma^2) - \frac{1}{2} \sum_{i=1}^{\Nobs} \left(\frac{x_i-\mu}{\sigma}\right)^2. \nonumber
\end{equation}
Setting the derivative of $\ln\mathcal{L}$ with respect to $\mu$ to zero yields 
\begin{equation}
    0  = -\frac{1}{2 \sigma^2} \sum_{i=1}^{\Nobs} \frac{\partial}{\partial \mu}\Big[(x_i - \mu)^2\Big]  = \frac{1}{\sigma^2} \sum_{i=1}^{\Nobs} (x_i -\mu) \implies \boxed{\mu_{\maxL}=\frac{1}{\Nobs}\sum_{i=1}^{\Nobs}x_i =\mathrm{mean}[x_i]}~.
    \label{eqn:optimize_gaussian_over_mu_no_selec}
\end{equation}
Similarly, optimizing over $\sigma^2$,
\begin{align}
    0 & = -\frac{1}{2}\frac{\partial}{\partial (\sigma^2)}  \Bigg[ 
        \Nobs \ln(2\pi\sigma^2)+\sum_{i=1}^{\Nobs} \left(\frac{x_i-\mu}{\sigma}\right)^2 
    \Bigg] 
    = -\frac{1}{2 \sigma^2} \Bigg[ 
        \Nobs - \frac{1}{\sigma^2} \sum_{i=1}^{\Nobs}(x_i - \mu)^2
    \Bigg]  \nonumber \\
    & \hspace{4cm}
    \implies \boxed{\sigma^2_{\maxL} = \frac{1}{\Nobs} \sum_{i=1}^{\Nobs}(x_i -\mathrm{mean}[x_i])^2 = \mathrm{std}[x_i]^2}~.
    \label{eqn:optimize_gaussian_over_sigma_no_selec}
\end{align}
Therefore, \textbf{without selection effects or measurement uncertainty, the Gaussian model's maximum likelihood parameters are guaranteed to be equivalent to the mean and standard deviation of the catalog samples.}

Next we include selection effects with a linear selection function, $\Pdet(x) = m(x-a)$. 
Here, the hierarchical likelihood is (cf. Eq.~\ref{eqn:hL_gaussian_with_Pdet_no_sig_meas}),
\begin{equation}
    \ln \mathcal{L}(\vec d \mid\mu,\sigma) = - \Nobs \ln [m(\mu-a)] -\frac{1}{2} \Nobs \ln(2\pi\sigma^2) - \frac{1}{2} \sum_{i=1}^{\Nobs} \left(\frac{\xmaxL-\mu}{\sigma}\right)^2.
    \label{eqn:log_hL_gaussian_with_Pdet_no_sig_meas}
\end{equation}
Following a similar procedure as in Eq.~\eqref{eqn:optimize_gaussian_over_mu_no_selec}, optimization over $\mu$ gives 
\begin{align}
     0 & = \frac{\partial}{\partial \mu}  \Bigg[ 
        -\Nobs \ln [m(\mu-a)] -
        \frac{1}{2} \sum_{i=1}^{\Nobs} \left(\frac{\xmaxL-\mu}{\sigma}\right)^2 
    \Bigg]  \nonumber \\
    0 & = - \frac{\Nobs}{\mu_{\maxL}-a} +\frac{1}{\sigma_{\maxL}^2} \sum_{i=1}^{\Nobs} (\xmaxL - \mu_{\maxL}) \nonumber\\
   0  & = \sigma^2_{\maxL} + \big(\mu_{\maxL} -a\big)\big(\mu_{\maxL} - \mathrm{mean}[\xmaxL]\big)~.
   \label{eqn:eq1_solve_linear_pdet_case}
\end{align}
The selection function term is not dependent on $\sigma^2$, so optimization over $\sigma^2$ is near-identical to Eq.~\eqref{eqn:optimize_gaussian_over_sigma_no_selec}, yielding
\begin{align}
    0 & = \sigma^2_{\maxL} - \frac{1}{\Nobs} \sum_{i=1}^{\Nobs} (\xmaxL -\mu_{\maxL})^2 \nonumber \\
    0 & = \sigma^2_{\maxL} - \mathrm{mean}[({\xmaxL})^2] + 2\mu_{\maxL}\mathrm{mean}[\xmaxL] - \mu_{\maxL}^2 ~.
    \label{eqn:eq2_solve_linear_pdet_case}
\end{align}
Equations \eqref{eqn:eq1_solve_linear_pdet_case} and \eqref{eqn:eq2_solve_linear_pdet_case} are a system of equations relating $\mu_{\maxL}$ and $\sigma^2_{\maxL}$, the solution of which is
\begin{equation}
    \boxed{
        \mu_{\maxL} = \mathrm{mean}[\xmaxL] + \Delta 
    }\hspace{1cm} 
    \boxed{
        \sigma^2_{\maxL} = \mathrm{std}[\xmaxL]^2 + \Delta ^2        
    }~.
    \label{eqn:optimize_gaussian_over}
\end{equation}
with 
\begin{equation}
     \Delta = \frac{1}{4}\left( r - \mathrm{sign}[r]\sqrt{r^2 - 8 \,\mathrm{std}\left[\xmaxL\right]^2} \right),~\quad r\equiv a - \mathrm{mean}[\xmaxL].
     \label{eqn:Delta}
\end{equation}
The quantity $\Delta$ is itself calculated from a quadratic equation; whether we take the additive or subtractive solution for $\Delta$ depends on if the detection probability increases or decreases with $x$, or equivalently, the sign of $r=a-\mathrm{mean}[\xmaxL]$.
Recalling that $0\leq\Pdet(x)\leq1$ for all $x$, the zero-crossing $a$ must lie at or outside the domain boundary of $x\in[x_{\rm min}, x_{\rm max}]$, i.e., this choice of $\Pdet(x)$ is only valid for bounded $x$.
The slope $m$ then must be 
\begin{equation*}
    \min\left[\, 0,\, \frac{1}{x_{\rm min} -a}\,\right] 
    \leq m \leq 
    \max\left[\,0, \,\frac{1}{x_{\rm max} -a} \,\right]~,
\end{equation*}
meaning $\Pdet$ must increase with $x$ if $a\leq x_{\min}\leq \mathrm{mean}[\xmaxL]$ ($\mathrm{sign}[r]=-1$) and decrease with $x$ if $a\geq x_{\max}\geq \mathrm{mean}[\xmaxL]$ ($\mathrm{sign}[r]=1$).
We note that for generic selection effects, it is not possible to solve for $\mu_{\maxL},\sigma_{\maxL}^2$ analytically. 
Our demonstrative toy model with $\Pdet(x)= m(x-a)$ is a special case.

\begin{figure}
    \centering
    \includegraphics[width=0.96\linewidth]{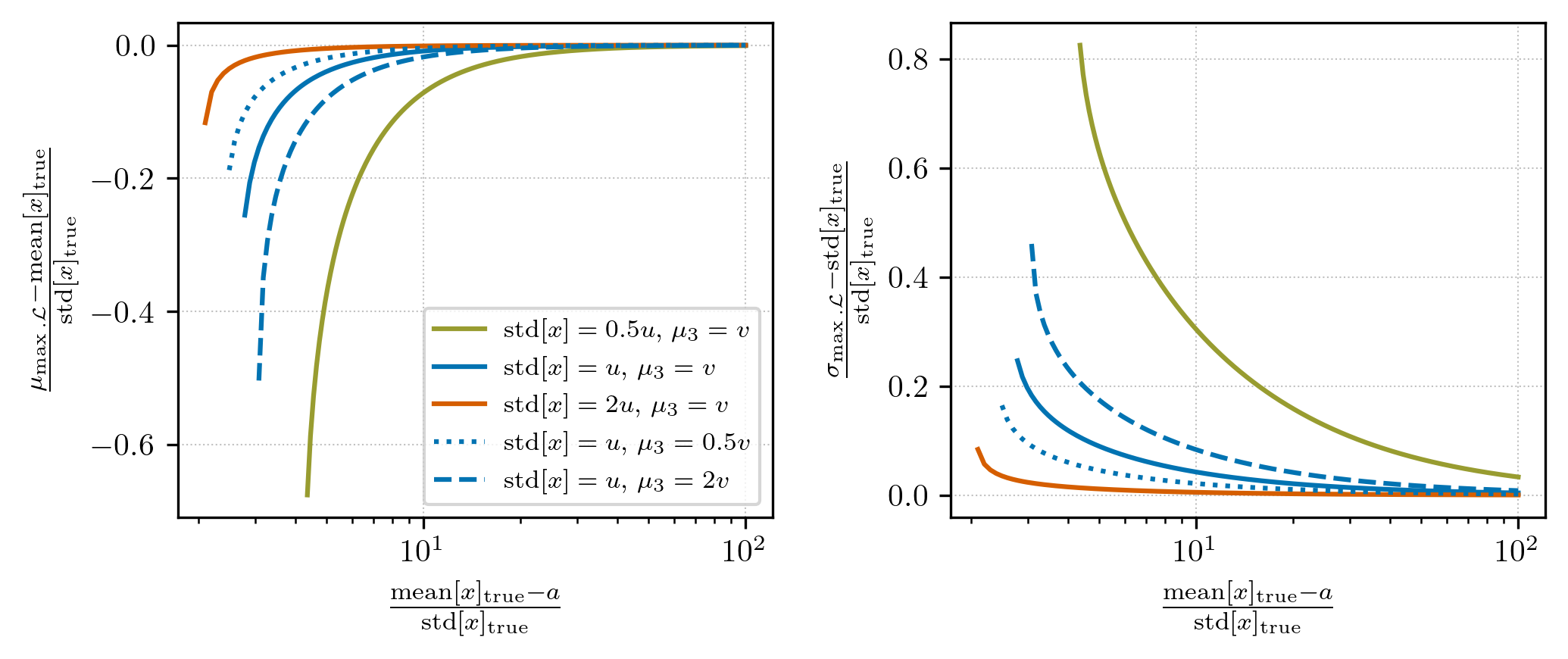}
    \caption{Bias in the maximum likelihood mean (left) and standard deviation (right) inferred by the Gaussian population model due to a linear selection function, $\Pdet(x) = m(x-a)$, as a function of difference between the true mean and the zero-crossing parameter $a$. 
    Different colors correspond to different true standard deviations, in units of $u=0.12$ (the true standard deviation of our Skewnormal population from Sec.~\ref{sec:toy_models_1D}). 
    Different linestyles correspond to different third central moments, $\mu_3$ (see Eq.~\ref{eqn:AlphaBetaRho}), in units of $v=0.0016$ (the true third central moment from the Skewnormal population).
    To visualize the relative degree of deviation incurred from selection effects, both the horizontal and vertical axes are scaled by the true standard deviation. As $|a|\to\infty$ (to the right on the horizontal axes), the selection function becomes flat and so selection effects become negligible, leading to non-biased moment estimates. When $a$ is close to the bulk of the population (to the left of the horizontal axes), Gaussian estimates of the mean and standard deviation become increasingly biased.}
    \label{fig:selection_bias}
\end{figure}

To quantify the accuracy of the Gaussian model in the presence of linear selection effects, we must compute the difference between Eq.~\eqref{eqn:optimize_gaussian_over} and the \textit{true} underlying population mean and variance,
\begin{align}
     \mathrm{mean}[x]_\mathrm{true} \equiv \int x \, p(x\mid \Lambda_{\rm true})\, dx~, 
     \qquad 
     \mathrm{std}[x]^2_{\rm true}  \equiv \int (x-\mathrm{mean}[x]_\mathrm{true})^2 \, p(x\mid \Lambda_{\rm true})\, dx ~.
     \nonumber
\end{align}
To assess, we consider the limit as $\Nobs \to \infty$, in which case, 
\begin{align}
    \mathrm{mean}[\xmaxL] 
    \to \mathrm{mean}[x]_{\rm obs} & \equiv \frac{\int x\,p_{\rm obs}(x\mid \Lambda_{\rm true})\,dx}{\int\,p_{\rm obs}(x\mid \Lambda_{\rm true})\,dx}
    = \frac{\int m\,x (x-a)\,p(x\mid \Lambda_{\rm true})\,dx}{\int\,m(x-a)\,p(x\mid \Lambda_{\rm true})\,dx}= \mathrm{mean}[x]_{\rm true} + \alpha
    \nonumber
\end{align}
and 
\begin{align}
    \mathrm{std}[\xmaxL]^2 
    \to \mathrm{std}[x]_{\rm obs}^2 & \equiv \frac{\int (x-\mathrm{mean}[x]_{\rm obs})^2\,p_{\rm obs}(x\mid \Lambda_{\rm true})\,dx}{\int\,p_{\rm obs}(x\mid \Lambda_{\rm true})\,dx} \nonumber \\ 
     \mathrm{std}[x]_{\rm obs}^2  & = \frac{\int m\,(x-\mathrm{mean}[x]_{\rm obs})^2 (x-a)\,p(x\mid \Lambda_{\rm true})\,dx}{\int\,m(x-a)\,p(x\mid \Lambda_{\rm true})\,dx} = \mathrm{std}[x]_{\rm true}^2  - \alpha^2 + \beta
     \nonumber
\end{align}
where, for ease of notation, we have introduced quantities  
\begin{equation}
    \alpha \equiv \frac{\mathrm{std}[x]_{\rm true}^2}{\rho}, \qquad \beta \equiv \frac{\int (x - \mathrm{mean}[x]_{\rm true})^3 \, p(x \mid \Lambda_{\rm true})~dx}{\rho} \qquad \rho \equiv \mathrm{mean}[x]_{\rm true} - a~,
    \label{eqn:AlphaBetaRho}
\end{equation}
where $\alpha$ and $\beta$ are, respectively, the variance and third central moment of the true distribution, each divided by shifted mean $\rho$.
Therefore, in the limit of $\Nobs \to \infty$, we can express the maximum likelihood Gaussian parameters under linear selection effects as
\begin{align}
    \boxed{
        \mu_{\maxL}=\mathrm{mean}[x]_{\rm true} + \gamma
    }
    \hspace{1cm} 
    \boxed{
        \sigma_{\maxL}^2 = \mathrm{std}[x]_{\rm true}^2 + \delta
    }
    \label{eqn:bias_in_gaussian_due_to_linear_selection}
\end{align}
where we used $\Delta$ (Eq.~\ref{eqn:Delta}) to re-write $\alpha$, $\beta$, and $\rho$ (Eq.~\ref{eqn:AlphaBetaRho}) into additional shorthand parameters of 
\begin{equation}
    \gamma = \frac{ 3\alpha-\epsilon}{4}, 
    \qquad 
    \delta = \beta -\alpha^2 +\left( \frac{ \alpha + \epsilon}{4}\right)^2, 
    \qquad 
    \epsilon = \rho - \mathrm{sign}[\rho]\sqrt{(\rho-3\alpha)^2-8\beta}~.
    \nonumber
\end{equation}
Even a simple, linear selection function leads to non-trivial shifts in the maximum likelihood mean and standard deviation recovered by the Gaussian model.
This bias is visualized in Fig.~\ref{fig:selection_bias}:
selection effects cause notable shifts in both the mean and standard deviation when $a$ is close to the bulk of the true underlying population, i.e., selection effects are differentially ``steep" over the population.
When $a$ is sufficiently far from the underlying distribution bulk, selection effects become negligible as $P_{\rm det}(x)$ is essentially flat over the domain of $x$ (everything is equally detectable).
The degree of impact is also a function of the true underlying population shape: narrower distributions have larger fractional bias in moments, as do distributions which are more highly skewed (larger third central moment).

\subsection{Optimizing the binned population model}
\label{subapp:analytic_L_optimization binned}

The natural logarithm of the binned population likelihood under an arbitrary selection function is (cf., Eq.~\ref{eqn:hL_binned_with_Pdet_no_sig_meas})
\begin{equation}
    \ln \mathcal{L}(\vec d \mid \vec h, \vec b) 
    ~= -\Nobs \ln\xi(\vec h, \vec b) +  \sum_{k=1}^{\Nbins}
        n_k\,\ln(h_k)~,\nonumber
\end{equation}
where
\begin{equation}
    \xi(\vec h, \vec b)
    = \int \Pdet(x) \sum_{k=1}^{\Nbins} \left[ h_k \,I_{[b_{k-1}, b_k)}(x) \right]\, dx = \sum_{k=1}^{\Nbins} h_k w_k~, \qquad w_k \equiv \int_{b_{k-1}}^{b_k} \Pdet(x) \, dx\nonumber
\end{equation}
Combining the above,
\begin{equation}
    \ln \mathcal{L}(\vec d \mid \vec h, \vec b) 
    ~= -\Nobs \ln \sum_{k=1}^{\Nbins} h_k w_k +  \sum_{k=1}^{\Nbins} n_k\,\ln(h_k)~.\nonumber
\end{equation}
To optimize the likelihood, we set its derivative with respect to each $h_j \in \vec h$ to zero: 
\begin{align}
    0 ~=~   \frac{\partial}{\partial h_j} \Big[-\Nobs \ln \sum_{k=1}^{\Nbins} h_k w_k+  \sum_{k=1}^{\Nbins} n_k\,\ln(h_k)\Big]  
    ~=~ -\Nobs  \frac{w_j}{\sum_{k=1}^{\Nbins} h_k w_k} + \frac{n_j}{h_j} 
    \quad \implies\quad 
    \boxed{\frac{n_j}{\Nobs} =\frac{h_j \,w_j}{\sum_{k=1}^{\Nbins} h_k\, w_k}}
    \nonumber 
\end{align}
meaning that the fraction of observed events falling within bin $j$ is proportional to the height of that bin under weights $\vec w$.
Therefore, the maximum likelihood parameters for a binned model is simply a density histogram inversely weighted by the average detection probability within each bin.
If $\Pdet(x)=1$ (no selection effects), then $w_j$ is simply the bin width $\Delta b$ and $\sum_{k=1}^{\Nbins}h_k \Delta b = 1$, by normalization, so $h_j = n_j / (\Nobs \Delta b)$, the definition of a density histogram.\\
\vspace{10px}

\twocolumngrid

\section{More one-dimensional results}
\label{app:more_results_1D}

\begin{figure*}
    \centering
    \includegraphics[width=\linewidth]{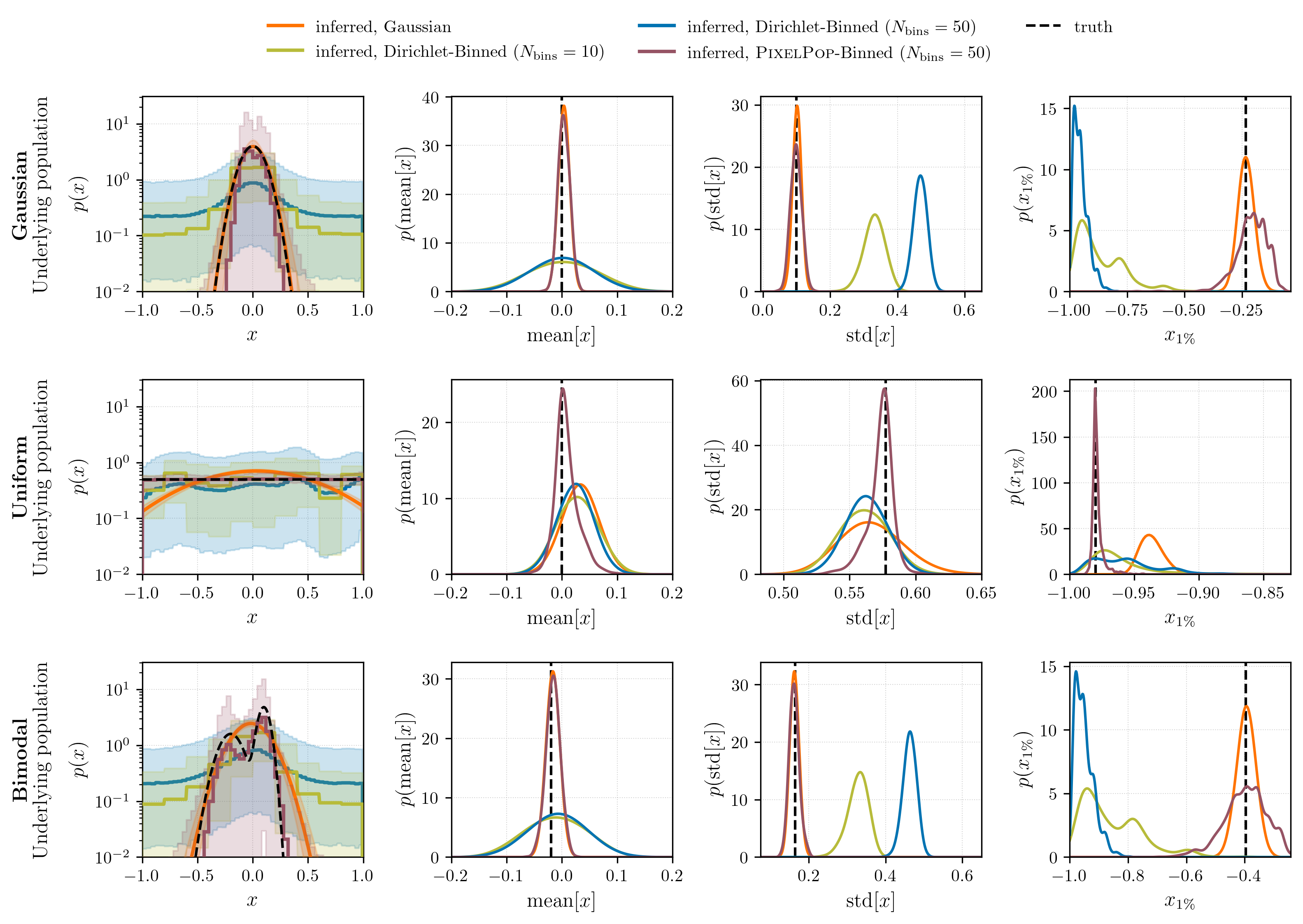}
    \caption{
    Recovery of Gaussian (top row), Uniform (middle row), and Bimodal (bottom row) underlying populations using the Gaussian model (orange), Dirichlet-Binned model with 10 bins (light green) and 50 bins (blue), and \PixelPop-Binned model with 50 bins (purple). 
    \textit{First column:} Comparison of the true underlying population (black-dashed) to the median (solid color) and 90\% CI (shaded) of the recovered population under each model. 
    \textit{Second through fourth columns:} Posteriors on $\mu$, $\sigma$, and $x_{1\%}$ under each model. 
    For visual ease, we here use Gaussian KDEs for the binned-model posteriors rather than histograms.}
    \label{fig:demo_more_pops}
\end{figure*}

We here showcase supplementary results from our analyses on the one-dimensional, 300 event catalogs using the Gaussian and binned population models described in Sec.~\ref{sec:toy_models_1D}. 
As in Sec.~\ref{subsec:motivating_example_gaussian_likelihoods}, we assume no selection effects act upon our single-event parameter $x$.

First, we compare the behavior of the Gaussian,  Dirichlet-Binned, and \textsc{PixelPop}-binned models when recovering underlying populations beyond just the Skewnormal population considered in the main text. 
Figure~\ref{fig:demo_more_pops} shows the inferred mean, standard deviation, and first-percentile ($x_{1\%}$) of three underlying populations: one Gaussian, one uniform, and one bimodal.
In all three cases, the Gaussian and \PixelPop-Binned models correctly infer the moments, even when the Gaussian model is a poor fit to the actual shape of the underlying truth. 
The Dirichlet-Binned model with both $\Nbins=10$ and $\Nbins=50$ correctly infers the mean for all three populations, but over-estimates the standard deviation in cases where the true population is narrower than the domain of $x$.
For the uniform population, both Dirichlet-Binned models find near-identical moment posteriors to the Gaussian model, while the \PixelPop-Binned model estimates its moments with higher precision.
The \PixelPop-Binned model also correctly measures  $x_{1\%}$ (a proxy for the distribution minimum) for all three populations, while the performance of the other models varies.
The induced prior on the first percentile under the Dirichlet-Binned models is strongly peaked near the domain minimum, leading to an accurate estimate of $x_{1\%}$ for the uniform population.
When the true population has minimal support near the domain edges (as is the case for the Gaussian and bimodal populations), the Dirichlet-Binned model consistently underestimates $x_{1\%}$ regardless of bin number.
Meanwhile, the Gaussian model over-estimates $x_{1\%}$ for the uniform population, as the true underlying distribution is flatter than a Gaussian distribution with the same moments. 

\begin{figure*}
    \centering
    \includegraphics[width=0.76\textwidth]{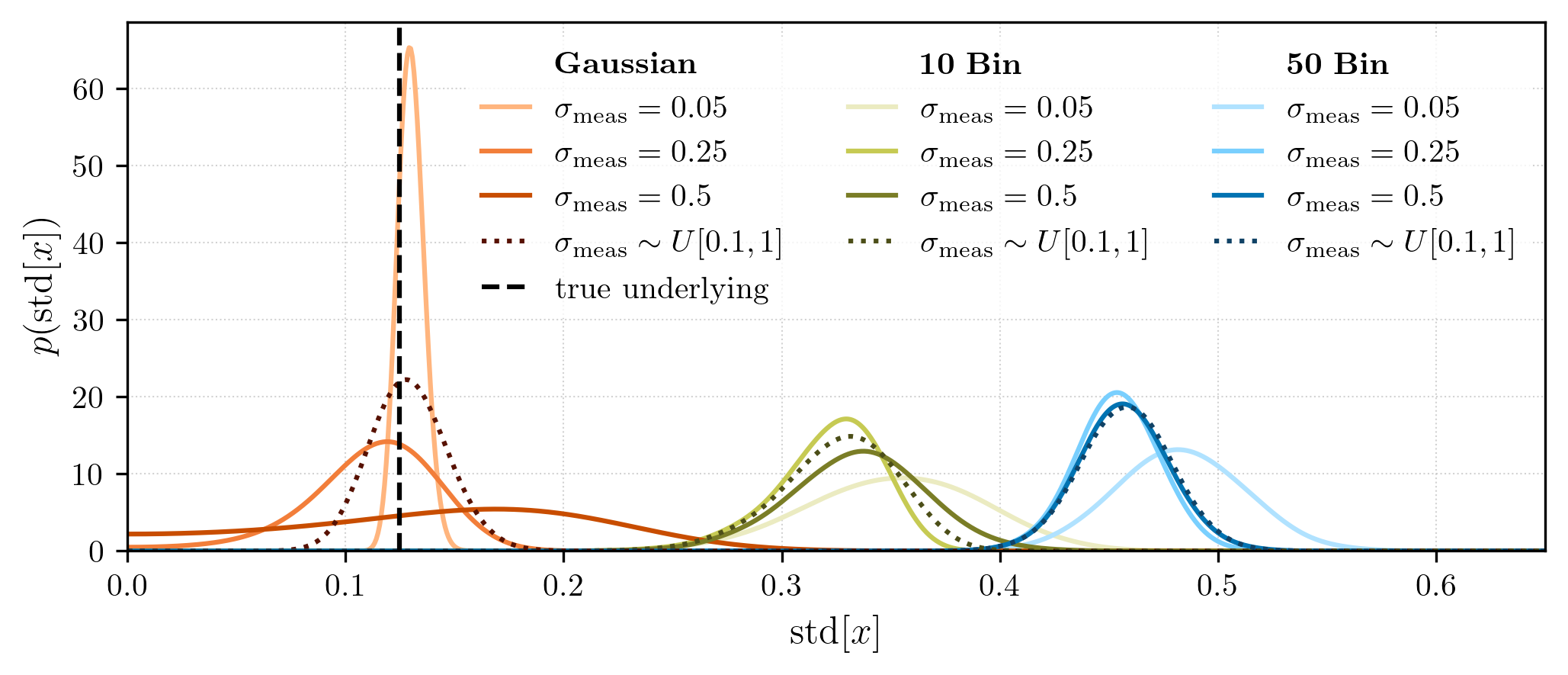}
    \caption{Recovered standard deviation of the 300 event Skewnormal population under a range of single-event measurement uncertainties ($\sigmameas$), using the Gaussian model (orange) and Dirichlet-Binned model with 10 bins (green) and 50 bins (blue).
    Within each color, darker shades of solid lines represent a higher $\sigmameas$, which is shared across all events in the catalog.
    The dotted lines show a case where $\sigmameas$ for each event is instead drawn uniformly between $0.1$ and $1$.
    We use Gaussian KDEs for the binned-model posteriors for ease of visualization.}
    \label{fig:varying_sigma_meas}
\end{figure*}

Next, Fig.~\ref{fig:varying_sigma_meas} shows posterior distributions on the standard deviation for catalogs drawn from the underlying Skewnormal population used throughout the main text but with different single-event measurement uncertainties $\sigmameas$, including a case where $\sigmameas$ is not shared between all events in the catalog. 
For the Gaussian model, smaller per-event measurement uncertainty yields a narrower $\sigma$ posterior, as expected. 
However, for the Dirichlet-Binned model, decreasing $\sigmameas$ actually increases the width of the $\sigma$ posterior. 
Additionally, the bias in the model with 50 bins is considerably larger than the bias in the model with only 10 bins. 

\begin{figure*}
    \centering
    \includegraphics[width=0.9\textwidth]{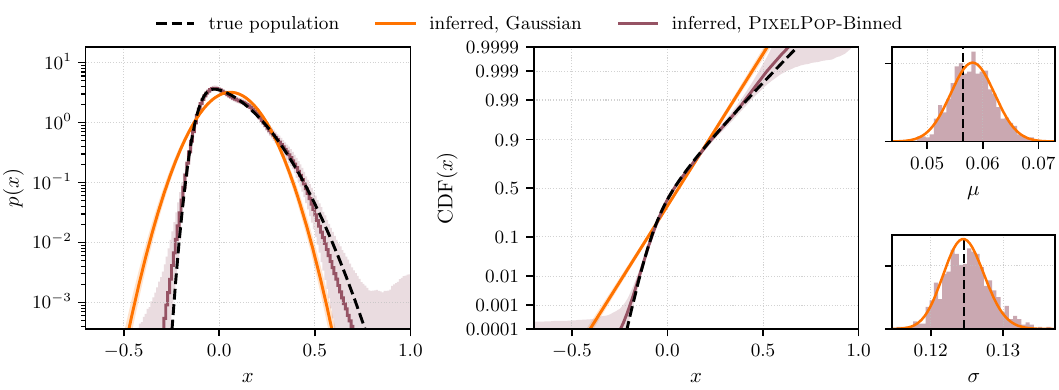}
    \caption{
    Comparison of inferred PDFs (left panel), CDFs (central panel), and population mean and width (right column) using the \PixelPop-Binned model with 200 bins (purple) and Gaussian model (orange), given 1000 observations with single-event measurement uncertainty $\sigmameas=0.01$ from our underlying Skewnormal population (black dashed). For the PDFs and CDFs, solid lines represent the inferred median while shaded bands encompass the 90\% CI.}
    \label{fig: pixelpop vs gaussian info rich catalog}
\end{figure*}

Finally, we show results from analyzing a more information-rich catalog drawn from our Skewnormal population: $N_{{\rm obs}} = 1000$ observations with $\sigma_{{\rm meas}} = 0.01$, using the \PixelPop-Binned and Gaussian models.
In Fig.~\ref{fig: pixelpop vs gaussian info rich catalog}, we see highly precise constraints: both the \PixelPop and Gaussian models correctly recover the true population moments at higher precision than in Fig.~\ref{fig:skewnorm_demo}. 
In addition, the smaller measurement uncertainty means the \PixelPop-Binned model can no longer support narrow, deep gaps below the measurement uncertainty scale. 
The higher precision also means we can now readily observe both the biases in the over-all shape of the inferred population density from the Gaussian model and the broad agreement in the \PixelPop-Binned model. 
The latter fails only in the deep, low density tails, due to the smoothing prior in the log density field.

\section{More two-dimensional results}
\label{app:more_results_2D}

\begin{figure*}
    \centering
    \includegraphics[width=0.95\linewidth]{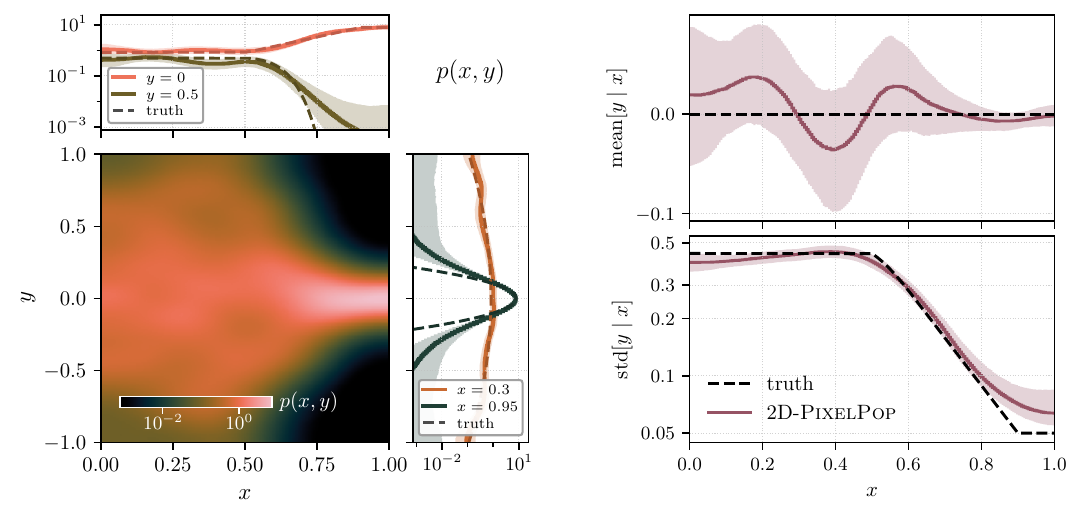}
    \caption{Two-dimensional \PixelPop field inference on the population with a width that drops rapidly for a high information catalog with $\Nobs = 1000$ and $\sigmameas = 0.01$ along both the $x$- and $y$-axes. 
    \textit{Left:} The median of the inferred two-dimensional $p(x, y)$ distribution, with slices on the inferred probability density along fixed $y$ in the upper panel and fixed $x$ in the right hand panel. 
    \textit{Right:} The implied mean and standard deviation of the conditional $p(y \mid x)$, as a function of $x$.
    }
    \label{fig: pixelpop 2D high info}
\end{figure*}

\begin{figure*}
    \centering
    \includegraphics[width=0.89\linewidth]{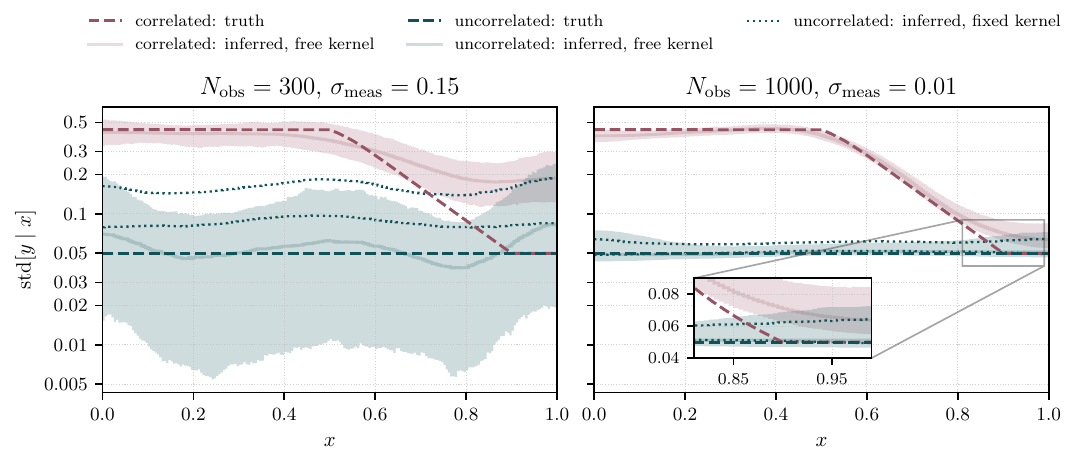}
    \caption{Comparison between the standard deviation inferred with the 2D-\PixelPop model for catalogs from two true populations: one where $\sigma_y$ is correlated with $x$ (as in the main text; violet) and one where $\sigma_y=0.05$ for all $y$ (teal).
    A catalog with GWTC-5.0-like size and $\sigmameas$ is shown in the left panel, while a more informative catalog is on the right.
    We show results for the \textit{uncorrelated} population when the \PixelPop kernel meta-parameters are inferred (shaded 90\% CI) versus intentionally mis-specified (dotted 90\% CI) by being fixed to the posterior median from the \textit{correlated} population.
    The mis-specified kernel explains some, but not all, of the bias in the inferred $\mathrm{std}[y\,|\,x\to1]$.
    }
    \label{fig: pixelpop 2D why bias}
\end{figure*}

\begin{figure*}
    \centering
    \includegraphics[width=0.9\textwidth]{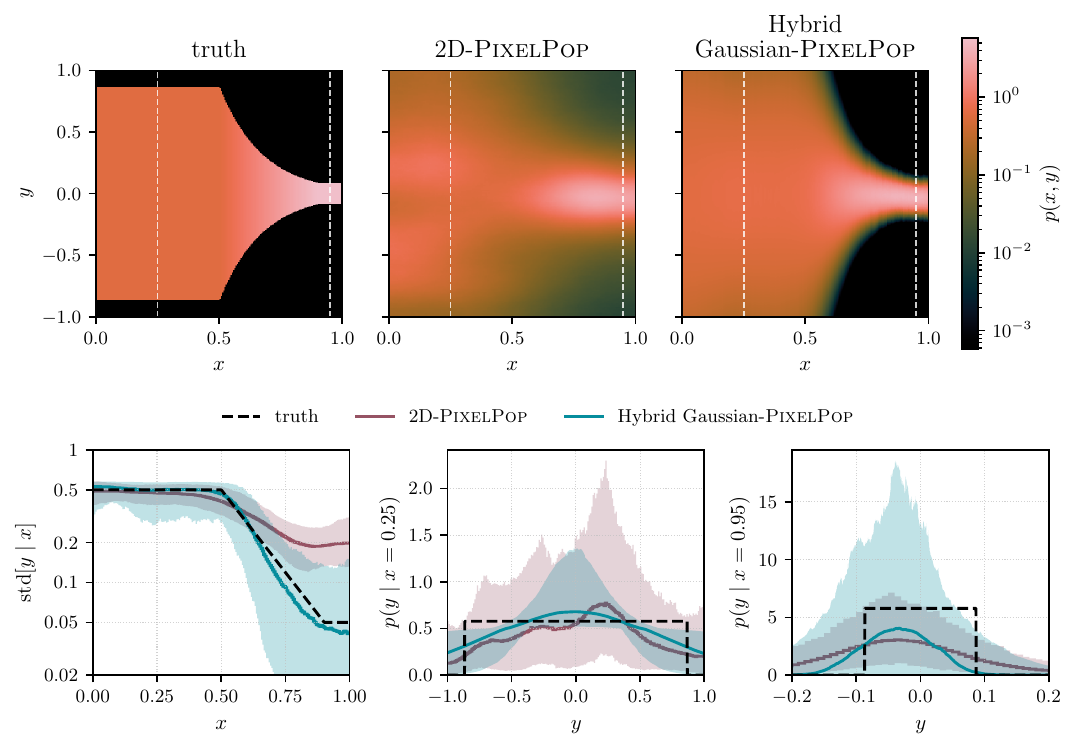}
    \caption{
    A comparison between inference with the 2D-\PixelPop and the Hybrid Gaussian-\PixelPop models, where the true underlying population $p(y\mid x)$ is a uniform distribution with sharp edges, rather than the Gaussian distribution shown in the main text.
    \textit{Upper row:} The joint distribution $p(x, y)$ for the truth (left) and the median inferred by the 2D-\PixelPop model (center) and Gaussian-\PixelPop model(right). 
    \textit{Lower row:} The standard deviation of the conditional $p(y\,|\, x)$ distribution as a function of $x$, for the two models as compared to the truth. The weakly-parametrized 2D-\PixelPop model fails to capture the narrow $p(y\,|\, x)$ distribution as $x\to 1$, while the hybrid model correctly captures the narrowing behavior. The central and right-hand panels show the conditional $p(y \,|\, x)$ distribution at fixed values of $x=0.25$ and $x=0.95$, where the distribution is broad and narrow, respectively.
    }
    \label{fig: truth U pixelpop 2D nobs 300 vs semi-par Gaussian pixelpop}
\end{figure*}

We conclude with supplementary results from the two-dimensional inference problem presented in Secs.~\ref{sec:toy_models_2D} and \ref{sec:better_priors}. 
Figure~\ref{fig: pixelpop 2D high info} shows 2D-\PixelPop inference on a catalog with $\Nobs = 1000$ and $\sigmameas = 0.01$. 
Compared to the  $\Nobs=300$, $\sigmameas =0.15$ catalog in the main text, the inference on this more informative set of events better captures the rapid narrowing of the distribution, but still misses the true width as $x\to 1$.

In Fig.~\ref{fig: pixelpop 2D why bias}, we explore hypotheses on where the 2D-\PixelPop model's bias in standard deviation originates, related to the kernel used in the Mat\'ern prior.
The stationary kernel adopted in the \PixelPop-Binned model's prior is characterized by metaparameters, which are inferred alongside the bin heights: an over-all field variance $\sigma$, length scales $\ell_x$ and $\ell_y$, and a smoothness $\nu$ (see Fig.~1 of \citet{Heinzel:2026}). 
We show that some, but not all, of the bias in the recovered population width is due to the mis-specified stationary kernel:
we analyze a true population with a constant width of $\sigma_y = 0.05$, but we fix the kernel to that inferred on the \textit{correlated} population from the main text. 
The fixed kernel result still exhibits a too-wide bias, but the \textit{degree} of bias comes down by about a factor of two. The same holds for the higher-information catalog. 

Finally, in Fig.~\ref{fig: truth U pixelpop 2D nobs 300 vs semi-par Gaussian pixelpop}, we show an example of inference where the true $p(y\,|\, x)$ population is not Gaussian, but rather a uniform distribution $U(-\sqrt{3}\sigma_y(x), \sqrt{3}\sigma_y(x))$, such that the mean is $\mu_y(x) = 0$ and standard deviation is $\sigma_y(x)$, given in Eq.~\eqref{eq: two d true population}. 
We compare the results of the 2D-\PixelPop model with the hybrid Gaussian-\PixelPop model (Sec.~\ref{sec:better_priors}), where we designed the latter to correctly measure the moments \textit{as a function of $x$}. 
Indeed the hybrid model succeeds over the whole space, but with the drawback that we do not expect it to correctly recover the actual shape of the joint distribution.

\twocolumngrid
\bibliographystyle{apsrev4-2} 
\bibliography{SimonaMasterBib,bibliography.bib}

@unpublished{Miller:2026buq,
    author = "Miller, Simona J. and Winney, Sophia and Chatziioannou, Katerina and Meyers, Patrick M.",
    title = "{Posterior Predictive Checks for Gravitational-wave Populations: Limitations and Improvements}",
    eprint = "2604.06090",
    archivePrefix = "arXiv",
    primaryClass = "gr-qc",
    reportNumber = "LIGO-P2600144",
    month = "4",
    year = "2026"
}

@article{Miller:2024sui,
    author = "Miller, Simona J. and Ko, Zoe and Callister, Tom and Chatziioannou, Katerina",
    title = "{Gravitational waves carry information beyond effective spin parameters but it is hard to extract}",
    eprint = "2401.05613",
    archivePrefix = "arXiv",
    primaryClass = "gr-qc",
    reportNumber = "LIGO-P2300453",
    doi = "10.1103/PhysRevD.109.104036",
    journal = "Phys. Rev. D",
    volume = "109",
    number = "10",
    pages = "104036",
    year = "2024"
}

@article{Miller:2020zox,
    author = "Miller, Simona and Callister, Thomas A. and Farr, Will",
    title = "{The Low Effective Spin of Binary Black Holes and Implications for Individual Gravitational-Wave Events}",
    eprint = "2001.06051",
    archivePrefix = "arXiv",
    primaryClass = "astro-ph.HE",
    doi = "10.3847/1538-4357/ab80c0",
    journal = "Astrophys. J.",
    volume = "895",
    number = "2",
    pages = "128",
    year = "2020"
}

@article{Callister:2022qwb,
    author = "Callister, Thomas A. and Miller, Simona J. and Chatziioannou, Katerina and Farr, Will M.",
    title = "{No Evidence that the Majority of Black Holes in Binaries Have Zero Spin}",
    eprint = "2205.08574",
    archivePrefix = "arXiv",
    primaryClass = "astro-ph.HE",
    doi = "10.3847/2041-8213/ac847e",
    journal = "Astrophys. J. Lett.",
    volume = "937",
    number = "1",
    pages = "L13",
    year = "2022"
}

@unpublished{GWTC5_cat,
    author = "Abac, A. G. and others",
    collaboration = "LIGO Scientific, VIRGO, KAGRA",
    title = "{GWTC-5.0: Observations from the Second Part of the Fourth LIGO-Virgo-KAGRA Observing Run and Updates to the Gravitational-Wave Transient Catalog}",
    eprint = "2605.27225",
    archivePrefix = "arXiv",
    primaryClass = "gr-qc",
    reportNumber = "LIGO-P2600152",
    month = "5",
    year = "2026"
}

@unpublished{GWTC5_RP,
    author = "Abac, A. G. and others",
    collaboration = "LIGO Scientific, Virgo, KAGRA",
    title = "{GWTC-5.0: Population Properties of Merging Compact Binaries}",
    eprint = "2605.27226",
    archivePrefix = "arXiv",
    primaryClass = "astro-ph.HE",
    reportNumber = "LIGO-P2600045",
    month = "5",
    year = "2026"
}

@article{GWTC4_RP,
    author = "Abac, A. G. and others",
    collaboration = "LIGO Scientific, Virgo, KAGRA",
    title = "{GWTC-4.0: Population Properties of Merging Compact Binaries}",
    eprint = "2508.18083",
    archivePrefix = "arXiv",
    primaryClass = "astro-ph.HE",
    reportNumber = "LIGO-P2400004",
    doi = "10.3847/2041-8213/ae771e",
    journal = "Astrophys. J. Lett.",
    volume = "1005",
    number = "2",
    pages = "L51",
    year = "2026"
}

@article{GWTC3_RP,
    author = "Abbott, R. and others",
    collaboration = "KAGRA, VIRGO, LIGO Scientific",
    title = "{Population of Merging Compact Binaries Inferred Using Gravitational Waves through GWTC-3}",
    eprint = "2111.03634",
    archivePrefix = "arXiv",
    primaryClass = "astro-ph.HE",
    reportNumber = "LIGO-P2100239 ; Data release: https://zenodo.org/record/5655785, LIGO-P2100239",
    doi = "10.1103/PhysRevX.13.011048",
    journal = "Phys. Rev. X",
    volume = "13",
    number = "1",
    pages = "011048",
    year = "2023"
}

@unpublished{Heinzel:2025ogf,
    author = "Heinzel, Jack and Vitale, Salvatore",
    title = "{When (not) to trust Monte Carlo approximations for hierarchical Bayesian inference}",
    eprint = "2509.07221",
    archivePrefix = "arXiv",
    primaryClass = "astro-ph.HE",
    month = "9",
    year = "2025"
}

@article{Rinaldi:2021bhm,
    author = "Rinaldi, Stefano and Del Pozzo, Walter",
    title = "{(H)DPGMM: a hierarchy of Dirichlet process Gaussian mixture models for the inference of the black hole mass function}",
    eprint = "2109.05960",
    archivePrefix = "arXiv",
    primaryClass = "astro-ph.IM",
    doi = "10.1093/mnras/stab3224",
    journal = "Mon. Not. Roy. Astron. Soc.",
    volume = "509",
    number = "4",
    pages = "5454--5466",
    year = "2021"
}

@article{Racine:2008qv,
    author = "Racine, Etienne",
    title = "{Analysis of spin precession in binary black hole systems including quadrupole-monopole interaction}",
    eprint = "0803.1820",
    archivePrefix = "arXiv",
    primaryClass = "gr-qc",
    doi = "10.1103/PhysRevD.78.044021",
    journal = "Phys. Rev. D",
    volume = "78",
    pages = "044021",
    year = "2008"
}

@article{Ajith:2009bn,
    author = "Ajith, P. and others",
    title = "{Inspiral-merger-ringdown waveforms for black-hole binaries with non-precessing spins}",
    eprint = "0909.2867",
    archivePrefix = "arXiv",
    primaryClass = "gr-qc",
    doi = "10.1103/PhysRevLett.106.241101",
    journal = "Phys. Rev. Lett.",
    volume = "106",
    pages = "241101",
    year = "2011"
}

@ARTICLE{Thrane:2019,
       author = {{Thrane}, Eric and {Talbot}, Colm},
        title = "{An introduction to Bayesian inference in gravitational-wave astronomy: Parameter estimation, model selection, and hierarchical models}",
      journal = {Publications of the Astronomical Society of Australia},
         year = 2019,
        month = mar,
       volume = {36},
          doi = {10.1017/pasa.2019.2},
archivePrefix = {arXiv},
       eprint = {1809.02293},
 primaryClass = {astro-ph.IM},
       adsurl = {https://ui.adsabs.harvard.edu/abs/2019PASA...36...10T}
}

@ARTICLE{emcee,
       author = {{Foreman-Mackey}, Daniel and {Hogg}, David W. and {Lang}, Dustin and {Goodman}, Jonathan},
        title = "{emcee: The MCMC Hammer}",
      journal = {Publications of the Astronomical Society of the Pacific},
         year = 2013,
        month = mar,
       volume = {125},
       number = {925},
        pages = {306},
          doi = {10.1086/670067},
archivePrefix = {arXiv},
       eprint = {1202.3665},
 primaryClass = {astro-ph.IM},
       adsurl = {https://ui.adsabs.harvard.edu/abs/2013PASP..125..306F}
}

@misc{h5py,
  author       = {Andrew Collette and
                  Thomas Kluyver and
                  Thomas A Caswell and
                  James Tocknell and
                  Jerome Kieffer and others},
  title        = {h5py: 3.2.1},
  month        = mar,
  year         = 2021,
  publisher    = {Zenodo},
  version      = {3.2.1},
  url          = {https://doi.org/10.5281/zenodo.4584676}
}

@misc{h5ify,
  author = {Matthew Mould},
  title = {h5ify: Save Python dictionaries into HDF5 files; load HDF5 files into Python dictionaries.},
  year = 2023,
  url = {https://github.com/mdmould/h5ify}
}

@software{jax,
  author = {James Bradbury and Roy Frostig and Peter Hawkins and Matthew James Johnson and Chris Leary and Dougal Maclaurin and George Necula and Adam Paszke and Jake Vander{P}las and Skye Wanderman-{M}ilne and Qiao Zhang},
  title = {{JAX}: composable transformations of {P}ython+{N}um{P}y programs},
  url = {http://github.com/google/jax},
  version = {0.2.5},
  year = {2018},
}

@article{matplotlib,
	Author = {Hunter, J. D.},
	Doi = {10.1109/MCSE.2007.55},
	url = {http://doi.org/10.1109/MCSE.2007.55},
	Journal = {Computing In Science \& Engineering},
	Number = {3},
	Pages = {90--95},
	Publisher = {IEEE COMPUTER SOC},
	Title = {Matplotlib: A 2D graphics environment},
	Volume = {9},
	Year = 2007
}

@Article{numpy,
     title         = {Array programming with {NumPy}},
     author        = {Charles R. Harris and K. Jarrod Millman and St{\'{e}}fan J.
                     van der Walt and Ralf Gommers and Pauli Virtanen and David
                     Cournapeau and Eric Wieser and Julian Taylor and Sebastian
                     Berg and Nathaniel J. Smith and Robert Kern and Matti Picus
                     and Stephan Hoyer and Marten H. van Kerkwijk and Matthew
                     Brett and Allan Haldane and Jaime Fern{\'{a}}ndez del
                     R{\'{i}}o and Mark Wiebe and Pearu Peterson and Pierre
                     G{\'{e}}rard-Marchant and Kevin Sheppard and Tyler Reddy and
                     Warren Weckesser and Hameer Abbasi and Christoph Gohlke and
                     Travis E. Oliphant},
     year          = {2020},
     month         = sep,
     journal       = {Nature},
     volume        = {585},
     number        = {7825},
     pages         = {357--362},
     doi           = {10.1038/s41586-020-2649-2},
     publisher     = {Springer Science and Business Media {LLC}},
     url           = {http://doi.org/10.1038/s41586-020-2649-2}
}

@unpublished{numpyro1,
  title={Composable Effects for Flexible and Accelerated Probabilistic Programming in NumPyro},
  author={Phan, Du and Pradhan, Neeraj and Jankowiak, Martin},
  year={2019},
  doi = {10.48550/arXiv.1912.11554},
  url = {https://doi.org/10.48550/arXiv.1912.11554},
  archivePrefix = {arXiv},
       eprint = {1912.11554}
}

@article{numpyro2,
  author    = {Eli Bingham and
               Jonathan P. Chen and
               Martin Jankowiak and
               Fritz Obermeyer and
               Neeraj Pradhan and
               Theofanis Karaletsos and
               Rohit Singh and
               Paul A. Szerlip and
               Paul Horsfall and
               Noah D. Goodman},
  title     = {Pyro: Deep Universal Probabilistic Programming},
  journal   = {J. Mach. Learn. Res.},
  volume    = {20},
  pages     = {28:1--28:6},
  year      = {2019},
  url       = {http://jmlr.org/papers/v20/18-403.html}
}

@ARTICLE{scipy,
  author  = {Virtanen, Pauli and Gommers, Ralf and Oliphant, Travis E. and
            Haberland, Matt and Reddy, Tyler and others},
  title   = {{{SciPy} 1.0: Fundamental Algorithms for Scientific
            Computing in Python}},
  journal = {Nature Methods},
  year    = {2020},
  volume  = {17},
  pages   = {261--272},
  adsurl  = {https://rdcu.be/b08Wh},
  doi     = {10.1038/s41592-019-0686-2},
	url = {http://doi.org/10.1038/s41592-019-0686-2}
}

@article{seaborn,
    doi = {10.21105/joss.03021},
    url = {https://doi.org/10.21105/joss.03021},
    year = {2021},
    publisher = {The Open Journal},
    volume = {6},
    number = {60},
    pages = {3021},
    author = {Michael L. Waskom},
    title = {seaborn: statistical data visualization},
    journal = {Journal of Open Source Software}
 }

@article{Alvarez-Lopez:2025ltt,
    author = "Alvarez-Lopez, Sofia and Heinzel, Jack and Mould, Matthew and Vitale, Salvatore",
    title = "{Nowhere Left to Hide: Revealing Realistic Gravitational-wave Populations in High Dimensions and High Resolution with PixelPop}",
    eprint = "2506.20731",
    archivePrefix = "arXiv",
    primaryClass = "astro-ph.HE",
    doi = "10.3847/2041-8213/ae81a9",
    journal = "Astrophys. J. Lett.",
    volume = "1006",
    number = "1",
    pages = "L5",
    year = "2026"
}

@unpublished{Alvarez-Lopez:2026ymo,
    author = "Alvarez-Lopez, Sofia and Heinzel, Jack and Vitale, Salvatore",
    title = "{Evidence for additional structure in the effective spin distribution hints at multiple formation pathways in GWTC-5.0}",
    eprint = "2606.12205",
    archivePrefix = "arXiv",
    primaryClass = "astro-ph.HE",
    month = "6",
    year = "2026"
}

@article{Antonini:2025zzw,
    author = "Antonini, Fabio and Callister, Thomas and Dosopoulou, Fani and Romero-Shaw, Isobel M. and Chattopadhyay, Debatri",
    title = "{Inferring the pair-instability mass gap from gravitational wave data}",
    eprint = "2506.09154",
    archivePrefix = "arXiv",
    primaryClass = "astro-ph.HE",
    doi = "10.1103/nxnr-pdyx",
    journal = "Phys. Rev. D",
    volume = "112",
    number = "6",
    pages = "063040",
    year = "2025"
}

@article{Baibhav:2020xdf,
    author = "Baibhav, Vishal and Gerosa, Davide and Berti, Emanuele and Wong, Kaze W. K. and Helfer, Thomas and Mould, Matthew",
    title = "{The mass gap, the spin gap, and the origin of merging binary black holes}",
    eprint = "2004.00650",
    archivePrefix = "arXiv",
    primaryClass = "astro-ph.HE",
    doi = "10.1103/PhysRevD.102.043002",
    journal = "Phys. Rev. D",
    volume = "102",
    number = "4",
    pages = "043002",
    year = "2020"
}

@article{Banagiri:2025dxo,
    author = "Banagiri, Sharan and Callister, Thomas A. and Adamcewicz, Christian and Doctor, Zoheyr and Kalogera, Vicky",
    title = "{Structure and Skewness of the Effective Inspiral Spin Distribution of Binary Black Hole Mergers}",
    eprint = "2501.06712",
    archivePrefix = "arXiv",
    primaryClass = "astro-ph.HE",
    doi = "10.3847/1538-4357/adf4c6",
    journal = "Astrophys. J.",
    volume = "990",
    number = "2",
    pages = "147",
    year = "2025"
}

@article{Callister:2021fpo,
    author = "Callister, Thomas A. and Haster, Carl-Johan and Ng, Ken K. Y. and Vitale, Salvatore and Farr, Will M.",
    title = "{Who Ordered That? Unequal-mass Binary Black Hole Mergers Have Larger Effective Spins}",
    eprint = "2106.00521",
    archivePrefix = "arXiv",
    primaryClass = "astro-ph.HE",
    doi = "10.3847/2041-8213/ac2ccc",
    journal = "Astrophys. J. Lett.",
    volume = "922",
    number = "1",
    pages = "L5",
    year = "2021"
}

@article{Callister:2023tgi,
    author = "Callister, Thomas A. and Farr, Will M.",
    title = "{Parameter-Free Tour of the Binary Black Hole Population}",
    eprint = "2302.07289",
    archivePrefix = "arXiv",
    primaryClass = "astro-ph.HE",
    doi = "10.1103/PhysRevX.14.021005",
    journal = "Phys. Rev. X",
    volume = "14",
    number = "2",
    pages = "021005",
    year = "2024"
}

@article{Cheng:2023ddt,
    author = "Cheng, April Qiu and Zevin, Michael and Vitale, Salvatore",
    title = "{What You Don{\textquoteright}t Know Can Hurt You: Use and Abuse of Astrophysical Models in Gravitational-wave Population Analyses}",
    eprint = "2307.03129",
    archivePrefix = "arXiv",
    primaryClass = "astro-ph.HE",
    reportNumber = "LIGO DCC: P2300200",
    doi = "10.3847/1538-4357/aced98",
    journal = "Astrophys. J.",
    volume = "955",
    number = "2",
    pages = "127",
    year = "2023"
}

@article{Damour:2001tu,
    author = "Damour, Thibault",
    title = "{Coalescence of two spinning black holes: an effective one-body approach}",
    eprint = "gr-qc/0103018",
    archivePrefix = "arXiv",
    reportNumber = "IHES-P-01-11",
    doi = "10.1103/PhysRevD.64.124013",
    journal = "Phys. Rev. D",
    volume = "64",
    pages = "124013",
    year = "2001"
}

@article{Edelman:2022ydv,
    author = "Edelman, Bruce and Farr, Ben and Doctor, Zoheyr",
    title = "{Cover Your Basis: Comprehensive Data-driven Characterization of the Binary Black Hole Population}",
    eprint = "2210.12834",
    archivePrefix = "arXiv",
    primaryClass = "astro-ph.HE",
    reportNumber = "LIGO-P2200312",
    doi = "10.3847/1538-4357/acb5ed",
    journal = "Astrophys. J.",
    volume = "946",
    number = "1",
    pages = "16",
    year = "2023"
}

@article{Farah:2023vsc,
    author = "Farah, Amanda M. and Edelman, Bruce and Zevin, Michael and Fishbach, Maya and Ezquiaga, Jose Mar{\'\i}a and Farr, Ben and Holz, Daniel E.",
    title = "{Things That Might Go Bump in the Night: Assessing Structure in the Binary Black Hole Mass Spectrum}",
    eprint = "2301.00834",
    archivePrefix = "arXiv",
    primaryClass = "astro-ph.HE",
    doi = "10.3847/1538-4357/aced02",
    journal = "Astrophys. J.",
    volume = "955",
    number = "2",
    pages = "107",
    year = "2023"
}

@article{Farah:2024xub,
    author = "Farah, Amanda M. and Callister, Thomas A. and Ezquiaga, Jose Mar{\'\i}a and Zevin, Michael and Holz, Daniel E.",
    title = "{No Need to Know: Toward Astrophysics-free Gravitational-wave Cosmology}",
    eprint = "2404.02210",
    archivePrefix = "arXiv",
    primaryClass = "astro-ph.CO",
    doi = "10.3847/1538-4357/ad9253",
    journal = "Astrophys. J.",
    volume = "978",
    number = "2",
    pages = "153",
    year = "2025"
}

@article{Fishbach:2018edt,
    author = "Fishbach, Maya and Holz, Daniel E. and Farr, Will M.",
    title = "{Does the Black Hole Merger Rate Evolve with Redshift?}",
    eprint = "1805.10270",
    archivePrefix = "arXiv",
    primaryClass = "astro-ph.HE",
    doi = "10.3847/2041-8213/aad800",
    journal = "Astrophys. J. Lett.",
    volume = "863",
    number = "2",
    pages = "L41",
    year = "2018"
}

@article{Fishbach:2019ckx,
    author = "Fishbach, Maya and Farr, Will M. and Holz, Daniel E.",
    title = "{The Most Massive Binary Black Hole Detections and the Identification of Population Outliers}",
    eprint = "1911.05882",
    archivePrefix = "arXiv",
    primaryClass = "astro-ph.HE",
    doi = "10.3847/2041-8213/ab77c9",
    journal = "Astrophys. J. Lett.",
    volume = "891",
    number = "2",
    pages = "L31",
    year = "2020"
}

@article{Fishbach:2022lzq,
    author = "Fishbach, Maya and Kimball, Chase and Kalogera, Vicky",
    title = "{Limits on Hierarchical Black Hole Mergers from the Most Negative \ensuremath{\chi} $_{eff}$ Systems}",
    eprint = "2207.02924",
    archivePrefix = "arXiv",
    primaryClass = "astro-ph.HE",
    reportNumber = "LIGO-P2200201",
    doi = "10.3847/2041-8213/ac86c4",
    journal = "Astrophys. J. Lett.",
    volume = "935",
    number = "2",
    pages = "L26",
    year = "2022"
}

@ARTICLE{Galaudage:2021rkt,
       author = {{Galaudage}, Shanika and {Talbot}, Colm and {Nagar}, Tushar and {Jain}, Deepnika and {Thrane}, Eric and {Mandel}, Ilya},
        title = "{Building Better Spin Models for Merging Binary Black Holes: Evidence for Nonspinning and Rapidly Spinning Nearly Aligned Subpopulations}",
      journal = {Astrophys. J. Lett.},
         year = 2021,
        month = nov,
       volume = {921},
       number = {1},
          eid = {L15},
        pages = {L15},
          doi = {10.3847/2041-8213/ac2f3c},
          url = {http://doi.org/10.3847/2041-8213/ac2f3c},
archivePrefix = {arXiv},
       eprint = {2109.02424},
 primaryClass = {gr-qc},
       adsurl = {https://ui.adsabs.harvard.edu/abs/2021ApJ...921L..15G}
}

@unpublished{Godfrey:2023oxb,
    author = "Godfrey, Jaxen and Edelman, Bruce and Farr, Ben",
    title = "{Cosmic Cousins: Identification of a Subpopulation of Binary Black Holes Consistent with Isolated Binary Evolution}",
    eprint = "2304.01288",
    archivePrefix = "arXiv",
    primaryClass = "astro-ph.HE",
    reportNumber = "LIGO-P2300073",
    month = "4",
    year = "2023"
}

@article{Golomb:2022bon,
    author = "Golomb, Jacob and Talbot, Colm",
    title = "{Searching for structure in the binary black hole spin distribution}",
    eprint = "2210.12287",
    archivePrefix = "arXiv",
    primaryClass = "astro-ph.HE",
    doi = "10.1103/PhysRevD.108.103009",
    journal = "Phys. Rev. D",
    volume = "108",
    number = "10",
    pages = "103009",
    year = "2023"
}

@article{Heinzel:2024jlc,
    author = "Heinzel, Jack and Mould, Matthew and {\'A}lvarez-L{\'o}pez, Sof{\'\i}a and Vitale, Salvatore",
    title = "{High resolution nonparametric inference of gravitational-wave populations in multiple dimensions}",
    eprint = "2406.16813",
    archivePrefix = "arXiv",
    primaryClass = "astro-ph.HE",
    doi = "10.1103/PhysRevD.111.063043",
    journal = "Phys. Rev. D",
    volume = "111",
    number = "6",
    pages = "063043",
    year = "2025"
}

@article{Hussain:2024qzl,
    author = "Hussain, Asad and Isi, Maximiliano and Zimmerman, Aaron",
    title = "{Hints of Spin-magnitude Correlations and a Rapidly Spinning Subpopulation of Binary Black Holes}",
    eprint = "2411.02252",
    archivePrefix = "arXiv",
    primaryClass = "astro-ph.HE",
    reportNumber = "LIGO-P2400522, UTWI-33-2024",
    doi = "10.3847/1538-4357/ae1574",
    journal = "Astrophys. J.",
    volume = "996",
    number = "1",
    pages = "71",
    year = "2026"
}

@article{Isi:2022cii,
    author = "Isi, Maximiliano and Farr, Will M. and Chatziioannou, Katerina",
    title = "{Comparing Bayes factors and hierarchical inference for testing general relativity with gravitational waves}",
    eprint = "2204.10742",
    archivePrefix = "arXiv",
    primaryClass = "gr-qc",
    reportNumber = "LIGO-P2200099",
    doi = "10.1103/PhysRevD.106.024048",
    journal = "Phys. Rev. D",
    volume = "106",
    number = "2",
    pages = "024048",
    year = "2022"
}

@article{Mould:2026nle,
    author = "Mould, Matthew and Tenorio, Rodrigo and Gerosa, Davide",
    title = "{Gravitational-wave astronomy requires population-informed parameter estimation}",
    eprint = "2604.15885",
    archivePrefix = "arXiv",
    primaryClass = "gr-qc",
    doi = "10.1103/blhd-ktbf",
    journal = "Phys. Rev. D",
    volume = "114",
    number = "2",
    pages = "L021302",
    year = "2026"
}

@article{Plunkett:2026pxt,
    author = "Plunkett, Cailin and Vitale, Salvatore and Callister, Thomas and Zevin, Michael",
    collaboration = "(Society of Physicists Interested in Non-Aligned Spins (SPINS)){\textdagger}, Society of Physicists Interested in Non-Aligned Spins (SPINS)",
    title = "{Signatures of a Subpopulation of Hierarchical Mergers in the GWTC-4 Gravitational-Wave Dataset}",
    eprint = "2601.07908",
    archivePrefix = "arXiv",
    primaryClass = "gr-qc",
    doi = "10.1103/n6p4-ftgq",
    journal = "Phys. Rev. Lett.",
    volume = "137",
    number = "2",
    pages = "021404",
    year = "2026"
}

@article{Ray:2024hos,
    author = "Ray, Anarya and Maga{\~n}a Hernandez, Ignacio and Breivik, Katelyn and Creighton, Jolien",
    title = "{Searching for Binary Black Hole Subpopulations in Gravitational-wave Data Using Binned Gaussian Processes}",
    eprint = "2404.03166",
    archivePrefix = "arXiv",
    primaryClass = "astro-ph.HE",
    reportNumber = "LIGO-P2400115",
    doi = "10.3847/1538-4357/adf22a",
    journal = "Astrophys. J.",
    volume = "991",
    number = "1",
    pages = "17",
    year = "2025"
}

@article{Talbot:2017yur,
    author = "Talbot, Colm and Thrane, Eric",
    title = "{Determining the population properties of spinning black holes}",
    eprint = "1704.08370",
    archivePrefix = "arXiv",
    primaryClass = "astro-ph.HE",
    doi = "10.1103/PhysRevD.96.023012",
    journal = "Phys. Rev. D",
    volume = "96",
    number = "2",
    pages = "023012",
    year = "2017"
}

@article{Talbot:2018cva,
    author = "Talbot, Colm and Thrane, Eric",
    title = "{Measuring the binary black hole mass spectrum with an astrophysically motivated parameterization}",
    eprint = "1801.02699",
    archivePrefix = "arXiv",
    primaryClass = "astro-ph.HE",
    doi = "10.3847/1538-4357/aab34c",
    journal = "Astrophys. J.",
    volume = "856",
    number = "2",
    pages = "173",
    year = "2018"
}

@article{Talbot:2023pex,
    author = "Talbot, Colm and Golomb, Jacob",
    title = "{Growing pains: understanding the impact of likelihood uncertainty on hierarchical Bayesian inference for gravitational-wave astronomy}",
    eprint = "2304.06138",
    archivePrefix = "arXiv",
    primaryClass = "astro-ph.IM",
    doi = "10.1093/mnras/stad2968",
    journal = "Mon. Not. Roy. Astron. Soc.",
    volume = "526",
    number = "3",
    pages = "3495--3503",
    year = "2023"
}

@article{Tong:2022iws,
    author = "Tong, Hui and Galaudage, Shanika and Thrane, Eric",
    title = "{Population properties of spinning black holes using the gravitational-wave transient catalog 3}",
    eprint = "2209.02206",
    archivePrefix = "arXiv",
    primaryClass = "astro-ph.HE",
    doi = "10.1103/PhysRevD.106.103019",
    journal = "Phys. Rev. D",
    volume = "106",
    number = "10",
    pages = "103019",
    year = "2022"
}

@article{Vitale:2022dpa,
    author = "Vitale, Salvatore and Biscoveanu, Sylvia and Talbot, Colm",
    title = "{Spin it as you like: The (lack of a) measurement of the spin tilt distribution with LIGO-Virgo-KAGRA binary black holes}",
    eprint = "2209.06978",
    archivePrefix = "arXiv",
    primaryClass = "astro-ph.HE",
    doi = "10.1051/0004-6361/202245084",
    journal = "Astron. Astrophys.",
    volume = "668",
    pages = "L2",
    year = "2022"
}

@article{Vitale:2025lms,
    author = "Vitale, Salvatore and Mould, Matthew",
    collaboration = "Society of Physicists Interested in Non-aligned Spins, SPINS, (Society of Physicists Interested in Non-aligned Spins, SPINS){\textdagger}",
    title = "{Long road to alignment: Measuring black hole spin orientation with expanding gravitational-wave datasets}",
    eprint = "2505.14875",
    archivePrefix = "arXiv",
    primaryClass = "astro-ph.HE",
    reportNumber = "INT-PUB-25-016",
    doi = "10.1103/drsl-n3wz",
    journal = "Phys. Rev. D",
    volume = "112",
    number = "8",
    pages = "083015",
    year = "2025"
}

@article{Zevin:2020gbd,
    author = "Zevin, Michael and Bavera, Simone S. and Berry, Christopher P. L. and Kalogera, Vicky and Fragos, Tassos and Marchant, Pablo and Rodriguez, Carl L. and Antonini, Fabio and Holz, Daniel E. and Pankow, Chris",
    title = "{One Channel to Rule Them All? Constraining the Origins of Binary Black Holes Using Multiple Formation Pathways}",
    eprint = "2011.10057",
    archivePrefix = "arXiv",
    primaryClass = "astro-ph.HE",
    doi = "10.3847/1538-4357/abe40e",
    journal = "Astrophys. J.",
    volume = "910",
    number = "2",
    pages = "152",
    year = "2021"
}

@article{Antonini:2025ilj,
    author = "Antonini, Fabio and Romero-Shaw, Isobel M. and Callister, Thomas and Dosopoulou, Fani and Chattopadhyay, Debatri and Ginat, Yonadav Barry and Gieles, Mark and Mapelli, Michela",
    title = "{Gravitational-wave constraints on the pair-instability mass gap and nuclear burning in massive stars}",
    eprint = "2509.04637",
    archivePrefix = "arXiv",
    primaryClass = "astro-ph.HE",
    doi = "10.1038/s41550-026-02847-0",
    journal = "Nature Astron.",
    volume = "10",
    number = "7",
    pages = "1049--1056",
    year = "2026"
}

@unpublished{Chatziioannou:2024hju,
    author = {Chatziioannou, K. and Dent, T. and Fishbach, M. and Ohme, F. and P{\"u}rrer, M. and Raymond, V. and Veitch, J.},
    title = "{Compact binary coalescences: gravitational-wave astronomy with ground-based detectors}",
    eprint = "2409.02037",
    archivePrefix = "arXiv",
    primaryClass = "gr-qc",
    month = "9",
    year = "2024", 
    note = "Invited review for Living Reviews in Relativity"
}

@article{DelPozzo:2018dpu,
    author = "Del Pozzo, W. and Berry, C. PL. and Ghosh, A. and Haines, T. S. F. and Singer, L. P. and Vecchio, A.",
    title = "{Dirichlet Process Gaussian-mixture model: An application to localizing coalescing binary neutron stars with gravitational-wave observations}",
    eprint = "1801.08009",
    archivePrefix = "arXiv",
    primaryClass = "astro-ph.IM",
    doi = "10.1093/mnras/sty1485",
    journal = "Mon. Not. Roy. Astron. Soc.",
    volume = "479",
    number = "1",
    pages = "601--614",
    year = "2018"
}

@article{Edelman:2021fik,
    author = "Edelman, Bruce and Doctor, Zoheyr and Farr, Ben",
    title = "{Poking Holes: Looking for Gaps in LIGO/Virgo{\textquoteright}s Black Hole Population}",
    eprint = "2104.07783",
    archivePrefix = "arXiv",
    primaryClass = "astro-ph.HE",
    reportNumber = "LIGO-P2100105",
    doi = "10.3847/2041-8213/abfdb3",
    journal = "Astrophys. J. Lett.",
    volume = "913",
    number = "2",
    pages = "L23",
    year = "2021"
}

@article{Edelman:2021zkw,
    author = "Edelman, Bruce and Doctor, Zoheyr and Godfrey, Jaxen and Farr, Ben",
    title = "{Ain{\textquoteright}t No Mountain High Enough: Semiparametric Modeling of LIGO{\textendash}Virgo{\textquoteright}s Binary Black Hole Mass Distribution}",
    eprint = "2109.06137",
    archivePrefix = "arXiv",
    primaryClass = "astro-ph.HE",
    reportNumber = "LIGO-P2100300",
    doi = "10.3847/1538-4357/ac3667",
    journal = "Astrophys. J.",
    volume = "924",
    number = "2",
    pages = "101",
    year = "2022"
}

@article{Essick:2022slj,
    author = "Essick, Reed and Farr, Will M. and Fishbach, Maya and Holz, Daniel E. and Katsavounidis, Erik",
    title = "{(An)isotropy measurement with gravitational wave observations}",
    eprint = "2207.05792",
    archivePrefix = "arXiv",
    primaryClass = "astro-ph.HE",
    doi = "10.1103/PhysRevD.107.043016",
    journal = "Phys. Rev. D",
    volume = "107",
    number = "4",
    pages = "043016",
    year = "2023"
}

@article{Fishbach:2017zga,
    author = "Fishbach, Maya and Holz, Daniel E.",
    title = "{Where Are LIGO{\textquoteright}s Big Black Holes?}",
    eprint = "1709.08584",
    archivePrefix = "arXiv",
    primaryClass = "astro-ph.HE",
    doi = "10.3847/2041-8213/aa9bf6",
    journal = "Astrophys. J. Lett.",
    volume = "851",
    number = "2",
    pages = "L25",
    year = "2017"
}

@article{Flanagan:2026ayy,
    author = "Flanagan, Elizabeth and Antonini, Fabio and Callister, Thomas and Chattopadhyay, Debatri and Dosopoulou, Fani and Romero-Shaw, Isobel and Stegmann, Jakob",
    title = "{Transitions in the Mass-ratio and Spin Properties of Binary Black Holes in GWTC-5}",
    eprint = "2606.14472",
    archivePrefix = "arXiv",
    primaryClass = "astro-ph.HE",
    doi = "10.3847/2041-8213/aeb120",
    journal = "Astrophys. J. Lett.",
    volume = "1011",
    number = "2",
    pages = "L53",
    year = "2026"
}

@unpublished{Flanagan:2026btu,
    author = "Flanagan, Elizabeth and Stegmann, Jakob and Romero-Shaw, Isobel and Callister, Thomas and Olejak, Aleksandra and Antonini, Fabio",
    title = "{Distinct spin properties and astrophysical origin of low mass binary black holes in gravitational wave data}",
    eprint = "2607.00565",
    archivePrefix = "arXiv",
    primaryClass = "astro-ph.HE",
    month = "7",
    year = "2026"
}

@article{Heinzel:2023hlb,
    author = "Heinzel, Jack and Biscoveanu, Sylvia and Vitale, Salvatore",
    title = "{Probing correlations in the binary black hole population with flexible models}",
    eprint = "2312.00993",
    archivePrefix = "arXiv",
    primaryClass = "astro-ph.HE",
    doi = "10.1103/PhysRevD.109.103006",
    journal = "Phys. Rev. D",
    volume = "109",
    number = "10",
    pages = "103006",
    year = "2024"
}

@article{LIGOScientific:2014pky,
    author = "Aasi, J. and others",
    collaboration = "LIGO Scientific",
    title = "{Advanced LIGO}",
    eprint = "1411.4547",
    archivePrefix = "arXiv",
    primaryClass = "gr-qc",
    doi = "10.1088/0264-9381/32/7/074001",
    journal = "Class. Quant. Grav.",
    volume = "32",
    number = "7",
    pages = "074001",
    year = "2015"
}

@article{KAGRA:2020tym,
    author = "Akutsu, T. and others",
    collaboration = "KAGRA",
    title = "{Overview of KAGRA: Detector design and construction history}",
    eprint = "2005.05574",
    archivePrefix = "arXiv",
    primaryClass = "physics.ins-det",
    doi = "10.1093/ptep/ptaa125",
    journal = "PTEP",
    volume = "2021",
    number = "5",
    pages = "05A101",
    year = "2021"
}

@article{VIRGO:2014yos,
    author = "Acernese, F. and others",
    collaboration = "VIRGO",
    title = "{Advanced Virgo: a second-generation interferometric gravitational wave detector}",
    eprint = "1408.3978",
    archivePrefix = "arXiv",
    primaryClass = "gr-qc",
    doi = "10.1088/0264-9381/32/2/024001",
    journal = "Class. Quant. Grav.",
    volume = "32",
    number = "2",
    pages = "024001",
    year = "2015"
}

@unpublished{Heinzel:2026,
    author = "Heinzel, Jack ",
    title = "An operator-based formalism for inference on the population of gravitational-wave sources",
    note = "On the DCC at https://dcc.ligo.org/LIGO-T2600472"
}

@unpublished{Hussain:2026mxk,
    author = "Hussain, Asad and Isi, Maximiliano and Zimmerman, Aaron",
    title = "{Three subpopulations of binary black holes in mass, spin magnitudes and tilts following GWTC-5}",
    eprint = "2610.32935",
    archivePrefix = "arXiv",
    primaryClass = "astro-ph.HE",
    reportNumber = "LIGO-P2600556, UT-WI-27-2026",
    month = "10",
    year = "2026"
}

@article{Mandel:2009pc,
    author = "Mandel, Ilya",
    title = "{Parameter estimation on gravitational waves from multiple coalescing binaries}",
    eprint = "0912.5531",
    archivePrefix = "arXiv",
    primaryClass = "astro-ph.HE",
    doi = "10.1103/PhysRevD.81.084029",
    journal = "Phys. Rev. D",
    volume = "81",
    pages = "084029",
    year = "2010"
}

@unpublished{Ray:2026uhm,
    author = "Ray, Shawn and others",
    title = "{Considering Numerical Relativity Surrogate Models for AGN Channel Merger Dynamics}",
    eprint = "2610.37895",
    archivePrefix = "arXiv",
    primaryClass = "astro-ph.HE",
    month = "10",
    year = "2026"
}

@article{Tenorio:2025nyt,
    author = "Tenorio, Rodrigo and Toubiana, Alexandre and Bruel, Tristan and Gerosa, Davide and Gair, Jonathan R.",
    title = "{Where did Heavy Binaries Go? Gravitational-wave Populations Using Delaunay Triangulation with Optimized Complexity}",
    eprint = "2509.19466",
    archivePrefix = "arXiv",
    primaryClass = "astro-ph.HE",
    doi = "10.3847/2041-8213/ae1cbd",
    journal = "Astrophys. J. Lett.",
    volume = "994",
    number = "2",
    pages = "L52",
    year = "2025"
}

@article{Tong:2025xir,
    author = "Tong, Hui and Callister, Thomas A. and Fishbach, Maya and Thrane, Eric and Antonini, Fabio and Stevenson, Simon and Romero-Shaw, Isobel M. and Dosopoulou, Fani",
    title = "{Subpopulation of low-mass, spinning black holes: Signatures of dynamical assembly}",
    eprint = "2511.05316",
    archivePrefix = "arXiv",
    primaryClass = "astro-ph.HE",
    doi = "10.1103/lnzm-d2k1",
    journal = "Phys. Rev. D",
    volume = "114",
    number = "8",
    pages = "083007",
    year = "2026"
}

@article{Toubiana:2023egi,
    author = "Toubiana, Alexandre and Katz, Michael L. and Gair, Jonathan R.",
    title = "{Is there an excess of black holes around 20 M{\ensuremath{\odot}}? Optimizing the complexity of population models with the use of reversible jump MCMC.}",
    eprint = "2305.08909",
    archivePrefix = "arXiv",
    primaryClass = "gr-qc",
    doi = "10.1093/mnras/stad2215",
    journal = "Mon. Not. Roy. Astron. Soc.",
    volume = "524",
    number = "4",
    pages = "5844--5853",
    year = "2023"
}

@article{Jaynes:1957,
  title = {Information Theory and Statistical Mechanics},
  author = {Jaynes, E. T.},
  journal = {Phys. Rev.},
  volume = {106},
  issue = {4},
  pages = {620--630},
  numpages = {0},
  year = {1957},
  month = {May},
  publisher = {American Physical Society},
  doi = {10.1103/PhysRev.106.620},
  url = {https://link.aps.org/doi/10.1103/PhysRev.106.620}
}

@unpublished{Callister:2026llp,
    author = "Callister, T. A. and Mayer, C. C. A. and Flanagan, E. and Antonini, F.",
    title = "{Global Structure of the Compact Binary Population: The Twin and Mixed Sequences}",
    eprint = "2612.18858",
    archivePrefix = "arXiv",
    primaryClass = "astro-ph.HE",
    month = "12",
    year = "2026"
}

@unpublished{Heinzel:2026bqm,
    author = "Heinzel, Jack and Mould, Matthew",
    title = "{Equal- and unequal-mass subpopulations of binary black holes with distinct spins}",
    eprint = "2612.18144",
    archivePrefix = "arXiv",
    primaryClass = "astro-ph.HE",
    month = "12",
    year = "2026"
}

@unpublished{Alvarez-Lopez:2026aiw,
    author = "Alvarez-Lopez, Sofia and Reyes, Ivan Juarez and Vitale, Salvatore and Farr, Ben and Farah, Amanda M.",
    title = "{Support for structure near $20\,M_\odot$ and $60\,M_\odot$ in the GWTC-5.0 binary black hole primary-mass distribution with two independent flexible analyses}",
    eprint = "2612.19004",
    archivePrefix = "arXiv",
    primaryClass = "astro-ph.HE",
    month = "12",
    year = "2026"
}

@ARTICLE{cmasher,
    author = {{van der Velden}, Ellert},
    title = "{CMasher: Scientific colormaps for making accessible,
        informative and 'cmashing' plots}",
    journal = {The Journal of Open Source Software},
    year = 2020,
    month = feb,
    volume = {5},
    number = {46},
    eid = {2004},
    pages = {2004},
    doi = {10.21105/joss.02004},
    archivePrefix = {arXiv},
    eprint = {2003.01069},
    primaryClass = {eess.IV},
    adsurl = {https://ui.adsabs.harvard.edu/abs/2020JOSS....5.2004V}
}

@misc{github_release,
  author       = {Simona J. Miller and Jack Heinzel},
  title        = {\texttt{strongly-vs-weakly-parametrized-models}},
  month        = dec,
  year         = 2026,
  publisher    = {Github},
  url          = {https://github.com/simonajmiller/strongly-vs-weakly-parametrized-models/}
}

\end{document}